\documentclass[10pt,twocolumn,letterpaper]{article}
\usepackage[pagenumbers]{cvpr}
\usepackage[T1]{fontenc}
\usepackage{graphicx}
\usepackage{amsmath,amssymb}
\usepackage{booktabs}
\usepackage{array}
\usepackage{tabularx}
\usepackage{float} % Keep compact tables beside the paragraphs that discuss them.
\usepackage{multirow}

\let\small\normalsize

\renewcommand{\Large}{\fontsize{14pt}{17pt}\selectfont}
\definecolor{cvprblue}{rgb}{0.21,0.49,0.74}
\usepackage[pagebackref,breaklinks,colorlinks,allcolors=cvprblue]{hyperref}
\def\confName{CVPR}
\def\confYear{2027}
\title{MechCraft: Towards Physics-Aware CAD Generation\\for Functional Mechanical Assemblies}
\author{MA Enze, Liu Jian, Du dazhao, Liu Zeyu, Guo Song\\The Hong Kong University of Science and Technology}
\begin{document}
\maketitle
\begin{abstract}
Computer-Aided Design (CAD) is fundamental to mechanical engineering. Recent
advances enable language models to generate CAD from drawings and design briefs,
yet satisfying mechanical requirements during iterative generation presents two
challenges: maintaining the correspondence between feedback and evolving
designs, and identifying the coupled effects of local revisions. To address
these challenges, we propose MechCraft, a physics-aware CAD generation framework
with two complementary components. First, the Version-Bound Evidence Harness
(VEH) binds executed geometry, measurements, kinematic checks, simulation
results, and views to the design version that produced them. Second, Receipt-
Grounded Revision (RGR) compares corresponding parts and interfaces across
versions under matched conditions, exposing how local edits affect related
requirements. Both components guide revision and candidate selection at
inference time. Furthermore, we introduce the MechCraft Evaluation Suite,
covering 15 drawing-guided tasks and seven requirement-driven families with
deterministic geometric and kinematic checks. MechCraft improves requirement
satisfaction for all four frontier models, raising the mean pass rate on
drawings from 35.63\% to 50.80\%. Controlled studies identify geometric
measurement as the main source of improvement in revision. On briefs, explicit
specification content improves completion by 23.36 percentage points at matched
prompt length, whereas standards text without numerical values lowers it.
\end{abstract}

\section{Introduction}
\label{sec:introduction}

\begin{figure}[t]
  \centering
  \includegraphics[width=\linewidth]{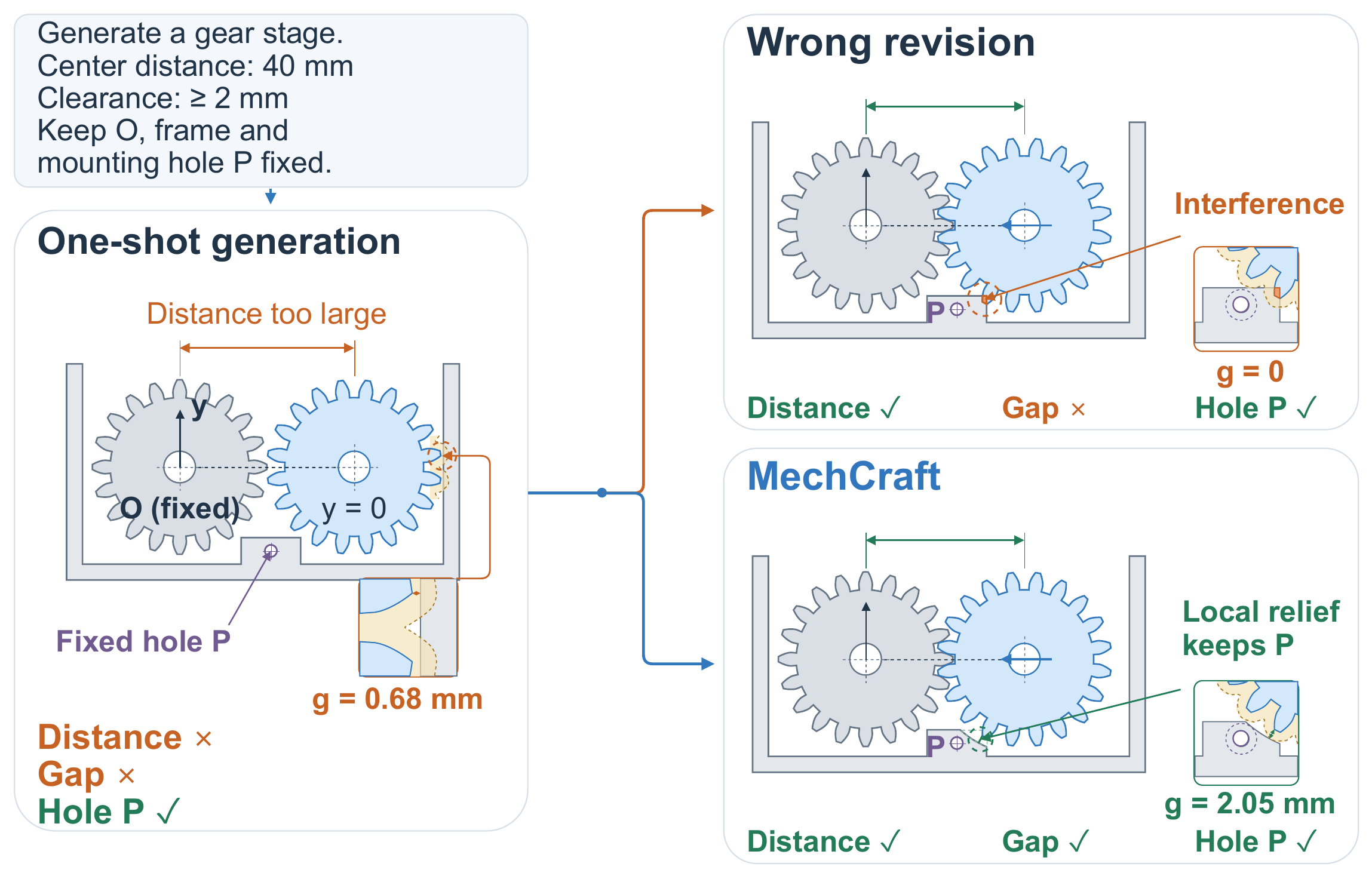}
  \caption{\textbf{Coupled requirements in a gear stage}. Moving the
  driven gear corrects its center distance but closes the clearance to the fixed
  seat; the revision is complete only when the seat contour is refined as well,
  which is the case a per-requirement record has to expose. Shaded bands mark the
  required 2\,mm clearance.}
  \label{fig:teaser}
\end{figure}

Computer-Aided Design (CAD) is fundamental to mechanical product development,
providing precise, editable representations of geometry and spatial
relationships. Generating CAD from engineering drawings and natural-language
briefs automates modeling, but the resulting designs must also satisfy
dimensional, interface, and motion requirements.

Recent advances in language and vision-language models enable CAD generation
from text~\cite{khan2024text2cad} and engineering
drawings~\cite{wang2025cad2program,qin2025drawing2cad}, including executable
modeling programs~\cite{guan2025cadcoder}. Feedback-driven approaches refine
candidates through execution errors, rendered views, and geometric
measurements~\cite{alrashedy2025cadcodeverify,mallis2025assistant,hu2026itercad,wu2026itercad},
while functional CAD generation incorporates physical
tests~\cite{zhang2026funcad}. Together, these sources provide evidence about executability, visual appearance,
and mechanical requirement satisfaction.

Two challenges arise when using such feedback for iterative generation. First,
observations must remain associated with the design versions that produced them,
as revisions can invalidate earlier measurements. Second, mechanical
requirements are coupled: correcting one relationship can violate another. As
illustrated in Fig.~\ref{fig:teaser}, moving a gear to correct its center
distance can reduce clearance to a neighboring seat. Effective revision
therefore requires version-specific observations and explicit comparison of
changes across related parts.

To address these challenges, we propose \textbf{MechCraft}, a physics-aware CAD generation framework that integrates version-bound evidence with cross-version revision analysis. The
Version-Bound Evidence Harness (VEH) executes each candidate program, exports its
parts to STEP, reads the geometry back, and stores the results with the CAD
version that produced them, including candidates that are later discarded.
Receipt-Grounded Revision (RGR) compares saved versions, matching observations by
part, instance pair, and sampling condition. Both components operate at inference
time with the original generator, exposing evidence about its current design.
Evaluating such a system needs a criterion that is not the rendered image, so we
also build the MechCraft Evaluation Suite: 15 drawing-guided tasks and seven
requirement-driven families under four prompt conditions, scored by deterministic
checks on dimensions, interfaces, and motion along a prescribed path.

Our results separate scale from cause. Across four frontier models MechCraft
raises the requirement pass rate on the drawing track from 35.63\% to 50.80\%,
and every model gains, by 13.40 to 16.56 points. A controlled ablation on a
shared starting design then isolates the feedback itself: execution feedback alone
repairs 16 of 186 open checks while breaking 19, a net loss, whereas geometric
measurement repairs 141, and views and RGR each add a smaller amount on top. On
the text track the decisive variable is the input rather than the interface:
specification content is worth 23.36 points at matched prompt length, and the gap
between detailed specifications and their length-matched control is positive in
all eight model configurations.

Our contributions are:
\begin{itemize}
\item \textbf{MechCraft}, a version-bound evidence interface that binds every
geometric and physical observation to the program and executed geometry that
produced it, and compares observations across builds.
\item The \textbf{MechCraft Evaluation Suite}, with requirement-level scoring over
15 drawing tasks and seven text-defined families, deterministic geometric and
kinematic checks, and a four-model comparison on both tracks.
\item A controlled attribution of the gain: geometric measurement is the main
effect, views and cross-version comparison add to it, and on briefs
specification content dominates while its length slightly hurts.
\end{itemize}

\section{Related Work}
\label{sec:related}

\paragraph{CAD generation and reconstruction.}
CAD datasets~\cite{koch2019abc,willis2021fusion,wu2021deepcad} support
generation of modeling sequences~\cite{xu2022skexgen,xu2023hnccad} and boundary
representations~\cite{jayaraman2023solidgen,xu2024brepgen}. Reconstruction
recovers CAD from point
clouds~\cite{liu2024point2cad,khan2024cadsignet,rukhovich2025recode} and
images~\cite{chen2025cadcrafter,li2025caddreamer}. Engineering drawings add
dimensional structure: PlankAssembly uses orthographic
views~\cite{hu2023plankassembly}, CAD2Program and Drawing2CAD recover parametric
programs~\cite{wang2025cad2program,qin2025drawing2cad}, and PHT-CAD and
CReFT-CAD study annotated primitives and projection
reasoning~\cite{niu2025phtcad,niu2025creftcad}. MechCraft uses engineering
feedback to guide revisions and decide which generated candidate to keep.

\paragraph{Language models for CAD programs.}
Text2CAD generates modeling sequences from
descriptions~\cite{khan2024text2cad}. CAD-Llama, CAD-GPT, and CAD-MLLM adapt
language models to CAD
representations~\cite{li2025cadllama,wang2025cadgpt,xu2024cadmllm};
Text-to-CadQuery and CAD-Coder generate executable
code~\cite{xie2025texttocadquery,guan2025cadcoder}; cadrille, CAD-RL, and
CME-CAD use reinforcement learning or expert
collaboration~\cite{kolodiazhnyi2025cadrille,niu2026cadrl,niu2026cmecad}. These
are model-side methods, complementary to MechCraft, which operates at inference
time and leaves the generator unchanged.

\paragraph{Feedback-driven agents.}
Interaction and revision are established components of language-model
agents~\cite{yao2023react,shinn2023reflexion,madaan2023selfrefine,chen2024selfdebug}.
External tools can improve correction~\cite{gou2024critic}, and agent interfaces
influence performance~\cite{yang2024sweagent}. CADFusion uses visual feedback
during training~\cite{wang2025cadfusion}; CADCodeVerify and Query2CAD refine
programs through verification or
self-refinement~\cite{alrashedy2025cadcodeverify,badagabettu2024query2cad};
CAD-Assistant supplies CAD tools~\cite{mallis2025assistant}; CAD-Refiner studies
iterative editing~\cite{yuan2026refiner}; IterCAD supplies a multimodal iterative
agent for visually grounded editing~\cite{hu2026itercad} and a second IterCAD
system repairs programs from orthographic
views~\cite{wu2026itercad}. MechCraft differs in what the feedback is attached
to: every observation is stored with the candidate that produced it, discarded or
not, and comparisons across builds are made under matched sampling conditions.

\paragraph{Multi-part and functional CAD generation.}
Mate and joint prediction operate on supplied
parts~\cite{jones2021automate,willis2022joinable}. Embodied CAD uses
solver-grounded modeling~\cite{liu2026embodied}; AADvark, ArtiCAD, and AssemCAD
use constraints, connectors, or geometry-backed interfaces for assembly
generation~\cite{adler2026aadvark,shui2026articad,dong2026assemcad}; FunCAD
generates mechanisms and connects functional requests to candidate-specific
simulation tests~\cite{zhang2026funcad}. MechCraft generates part geometry
together with placements, measures the resulting interfaces, and evaluates motion
along a prescribed path on those same solids, so a local edit is judged by what it
perturbs rather than by how the mechanism is described.

\paragraph{Evaluation of engineering CAD.}
Shape similarity and executability describe what a CAD model looks like and
whether it runs, whereas engineering tasks additionally require local dimensions,
interfaces, and prescribed relationships to be correct. MechVQA evaluates drawing
understanding~\cite{kou2026mechvqa}; CADGenBench evaluates generated or edited
STEP models~\cite{cadgenbench2026}; CADEngBench includes engineering checks,
edits, and finite-element analysis~\cite{singh2026cadengbench}. MechCraft scores
submitted geometry against the requirements stated in its own input, so a lower
score cannot be traded for a different but equally valid design, and it scores
motion along a prescribed path, not only static shape.

\section{Method}
\label{sec:method}

\subsection{Problem Formulation}
\label{sec:problem}

Given an engineering drawing or a design brief $x$, we generate an editable
CadQuery program $c$ whose execution yields
\begin{equation}
 M=\operatorname{CAD}(c)=\{(S_k,T_k)\}_{k=1}^{K},
 \label{eq:model}
\end{equation}
with $K$ instances, local solid $S_k$, and placement $T_k\in\mathrm{SE}(3)$;
instances may share a part solid. The input states requirements
$\mathcal{R}(x)=\{r_j\}_{j=1}^{n_x}$ on dimensions, interfaces, and relationships
between parts. Each requirement is a triple $r_j=(\Omega_j,f_j,I_j)$: the
features or configuration it concerns, a measurement, and an acceptable set. Its
indicator is
\begin{equation}
 s_j(M)=\mathbf{1}\bigl[f_j(M;\Omega_j)\in I_j\bigr],
 \label{eq:requirement}
\end{equation}
and the score of a submission is the mean of $s_j$ over applicable requirements
(Sec.~\ref{sec:metrics}). The measurement $f_j$ may be a distance, an
intersection volume, a feature dimension read from the B-Rep, a pose relation
along a prescribed motion, or a contact response under load. The formulation
admits multiple valid completions, which is why the score is defined per
requirement rather than by similarity to a reference model: a design that
decomposes a housing differently, or reaches a specified clearance by a different
path, is scored on whether the clearance holds.

\subsection{Overview}
\label{sec:overview}

\begin{figure*}[t]
\centering
\includegraphics[width=\textwidth]{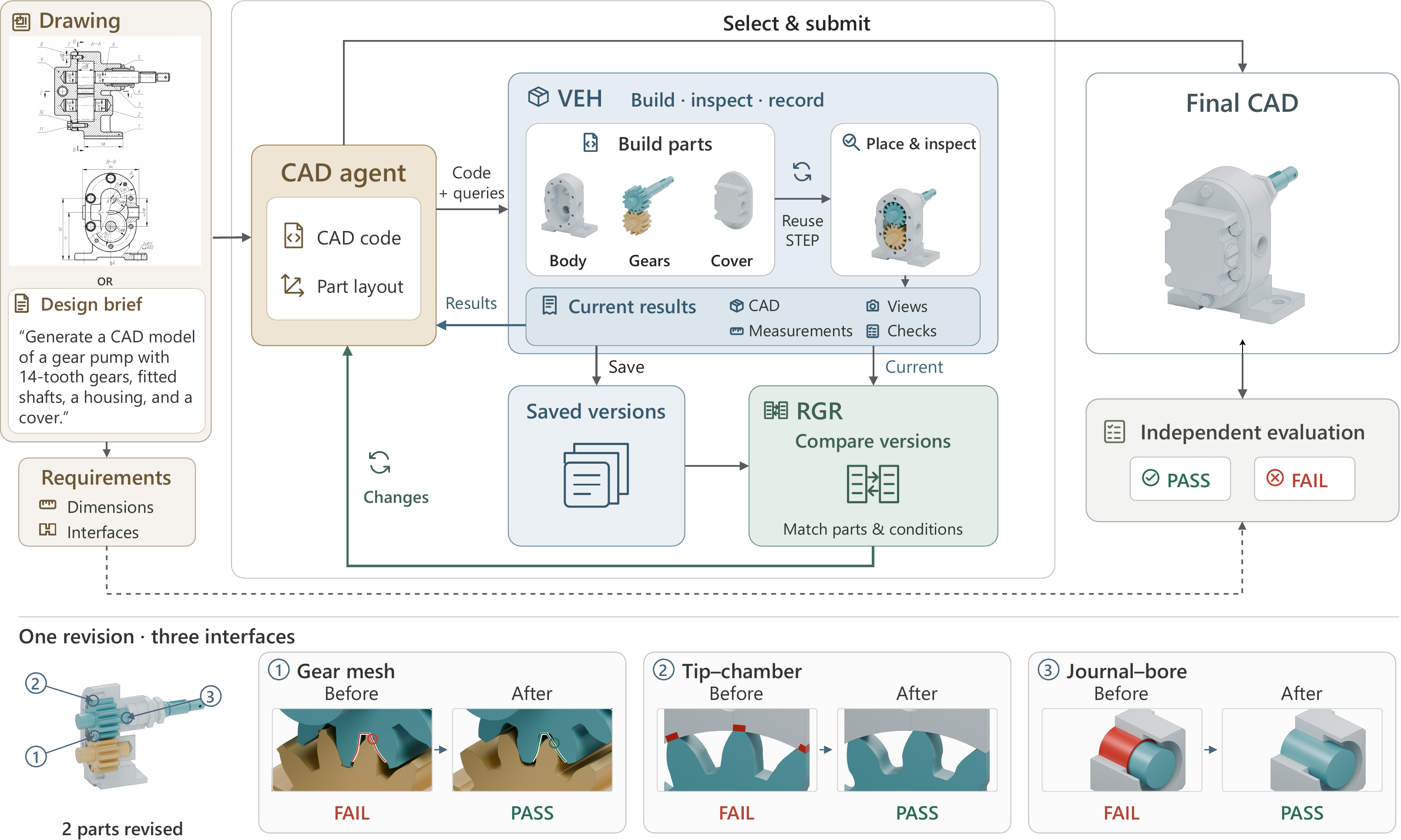}
\caption{\textbf{MechCraft.} VEH executes generated CAD code, reuses unchanged
STEP geometry, and stores current results (CAD, measurements, views, and checks)
with each saved version. RGR compares versions by matching parts, instance
pairs, and sampling conditions. The agent selects a saved version as the final
CAD for independent evaluation against the requirements. Bottom: a gear-pump example illustrates
one coordinated revision of two gear shafts, with
before/after checks at three local interfaces.}
\label{fig:overview}
\end{figure*}

The model generates CAD code and a part layout, executes and inspects candidates,
then revises or selects a saved version as the final CAD
(Fig.~\ref{fig:overview}). The generator itself is unchanged and stays a black
box; the sections below describe what is stored, what is measured, and what is
compared.

\subsection{Version-Bound Evidence Harness}
\label{sec:veh}

VEH exports each candidate's parts to STEP, reads them back, applies instance
placements, and records the results: CAD geometry, measurements, views, and
checks. Each saved version retains its source code, part layout, and results, so an
observation remains tied to its candidate after later edits and a discarded
candidate keeps its evidence. A part whose program is unchanged between two builds
reuses its STEP export, so the surviving parts carry identical geometry into both
versions, which is what makes their comparison meaningful.

\paragraph{Measuring mechanical relationships.}
From the read-back solids, VEH records validity, volume, bounding dimensions, and
cylindrical features, checks pairwise intersections, and answers targeted queries.
For instance pair $(i,j)$ at configuration $u$ it measures
\begin{equation}
 \begin{aligned}
 d_{ij}^{(t)}(u)&=\operatorname{dist}
    \bigl(B_i^{(t)}(u),B_j^{(t)}(u)\bigr),\\
 w_{ij}^{(t)}(u)&=\operatorname{Vol}
    \bigl(B_i^{(t)}(u)\cap B_j^{(t)}(u)\bigr),
 \end{aligned}
 \label{eq:pair}
\end{equation}
where $B_i^{(t)}(u)=T_i^{(t)}(u)S_i^{(t)}$ is the placed solid of candidate $t$,
with $d$ in mm and $w$ in mm$^3$. A minimum-clearance requirement uses $d$ and
$I_j=[g_{\min},\infty)$; an interference requirement uses $w$ and $I_j=\{0\}$; a
fit requirement uses the pair of cylinder radii over the region where the two
instances overlap along their common axis. The two quantities fail differently:
under-clearance is a small positive distance between disjoint solids and is easy to
miss in a rendering, while interference is an intersection volume that is visible
only if the renderer happens to expose it. Both are exact functions of the read-back
B-Rep, so neither depends on view selection, camera, or resolution.

\paragraph{Connecting measurements to visual inspection.}
A targeted view identifies the CAD version, instance pair, and frame of the
measurement it illustrates, so a view cannot be rendered against a build other than
the one it explains. This is the one place where VEH is deliberately redundant: the
number is authoritative and the image is for the modeller, and a disagreement
between them indicates a stale view rather than a measurement error.

\subsection{Motion and Contact Evaluation}
\label{sec:physical}

Geometric checks decide whether parts fit at a configuration; they do not decide
whether a mechanism moves. A kinematic check poses the assembly along a prescribed
motion, samples $L$ frames, and measures the same pair relations at each frame. It
establishes that a mechanism reaches its required configurations without
interference, which a static check misses: a path that passes through a wall is
invisible to a single pose.

A physical check asks whether the mechanism transmits motion under load. VEH runs
rigid-body contact simulation through a fixed FunCAD/PyChrono backend, taking a
saved CAD version and a test operator that specifies density, boundary conditions,
loading, contact parameters, and solver settings, so two candidates are compared
under one physical contract rather than under two different runs. In the gear-pair
test an input torque drives the generated gear solids on explicit ideal spindles
and the output motion follows from simulated contact between the teeth, with
time-step and solver refinements used to assess numerical consistency, and the
check measures the resulting motion against a requirement on whether the mechanism
turns and how far.

Motion observations are stored with the hash of the source geometry and the
conditions that produced them, so a trace is bound to a build as a distance is.
Because the observation is taken on submitted solids rather than on the model's
description of them, a gear pair that does not turn under load is a failure no
rendering reveals and no restated intent repairs. The mechanism experiments in
Sec.~\ref{sec:motion-results} exercise the kinematic check, which is the part of
this machinery the suite reports results for.

\subsection{Receipt-Grounded Revision}
\label{sec:rgr}

RGR compares saved CAD versions. It matches part descriptors and instance
placements by identifier and intersections by instance pair, then reports
additions, removals, and changes. Measurement comparisons pair the current query
with the latest earlier query over the same arguments or a baseline query from a
saved version selected by the model. A sample key
$q=(\{i,j\},\sigma,\tau,L,\ell)$ records the instance pair, study, duration, frame
count, and frame index; for shared keys the comparison record is
\begin{equation}
 C_{a\rightarrow b}(q)=
 \bigl(\mathbf y_a(q),\mathbf y_b(q)\bigr),\quad
 \mathbf y_t(q)=\bigl(d_t(q),w_t(q)\bigr),
 \label{eq:compare}
\end{equation}
with unmatched keys reported rather than dropped, so a comparison shows where
sampling differs as well as where geometry differs.

The alignment is by identity, not by position: two candidates may place the same
instance at different coordinates, and matching by nearest coordinate would pair
the wrong parts after a large move, whereas matching by identifier keeps the
correspondence stable across exactly the edits that displace geometry. What the
model receives is a change list keyed by part and by interface, which is the form
in which a coupled requirement is decided: the record shows that the gear-to-seat
distance fell below its lower bound in the same build in which the center distance
came into range (Fig.~\ref{fig:teaser}). A submission can name any candidate built
during the run, including one that was superseded and later made preferable
again.

\section{MechCraft Evaluation Suite}
\label{sec:eval-suite}

A benchmark for this task has to score a design against the requirements in its
input, not against a stored answer. The suite is built around that constraint:
every task carries a requirement set derived from the input, measured
deterministically on the submitted STEP geometry, and reported with the
denominator it was divided by.

\subsection{Tasks and Specifications}
\label{sec:tracks}

\paragraph{Drawing-guided generation.}
From the Hard split of MechVQA~\cite{kou2026mechvqa} we select 15 cases with
engineering drawings, each input providing the full drawing and its
source-resolution tiles. The model writes a CAD program defining part geometry and
placements. Each task carries a requirement set over dimensions, features,
inter-part relationships, and prescribed configurations, derived from the
drawing's annotations where they state a value and from geometric measurement of
the drawing where they do not. The 15 tasks span gearboxes, a pneumatic cylinder, a
gate valve, an adjustable tailstock, a safety valve, and further assemblies of the
same families, and they differ in how much of the requirement is stated in the
drawing and how much has to be inferred from the views.
Supplementary Sec.~1 gives the two sources a requirement can come from; the
per-task sets are distributed with the suite.

\paragraph{Requirement-driven generation.}
We construct seven task families: gate, ball, and butterfly valves; pneumatic and
hydraulic cylinders; and spur and bevel gears (Table~\ref{tab:families}). Each
family is instantiated under four prompt conditions. \textbf{Function only}
states the intended function and motion. \textbf{Add standards} adds relevant
standards and design relationships. \textbf{Detailed specifications} supplies
dimensions, component lists, and interface relationships. \textbf{Length control}
expands the functional brief to the detailed prompt's length using general
instructions without new engineering content. The seven families yield 28
prompts; Supplementary Sec.~2 defines the four conditions and their length
matching, and the prompts are distributed with the suite.

\begin{table}[t]
\centering\small
\caption{\textbf{Text-track families and shared checks.} Each design uses its
family's subset of 41 common geometric checks. Nominal specifications identify
the task family; prompt conditions vary how much is stated. Cylinder sizes
are bore $\times$ stroke (mm); gear modules $m_n/m_e$ are normal/large-end
values (mm), and $z$ gives tooth counts.}
\label{tab:families}
\setlength{\tabcolsep}{3pt}
\begin{tabularx}{\linewidth}{@{}lXr@{}}
\toprule
Family & Nominal specification & Checks\\
\midrule
Gate valve & DN40, PN16 & 5\\
Ball valve & DN50, PN16 & 4\\
Butterfly valve & DN100, PN16 & 6\\
Pneumatic cylinder & $50\times100$ & 6\\
Hydraulic cylinder & $50\times100$ & 6\\
Spur gear & $m_n=2$, $z=18/36$ & 7\\
Bevel gear & $m_e=3$, $z=20/40$ & 7\\
\midrule
Total & & 41\\
\bottomrule
\end{tabularx}
\end{table}

\paragraph{Requirement grounding.}
The text track defines 82 checks across the seven families: 21 structural, and 61
geometric comprising the 41 common items, 8 functional-goal, 10 specification, and
2 derived quantities. The 41 common checks form a fixed bank shared by all four
prompt conditions; each design is scored on its family's 4--7 of them, so
dimensions introduced only by the detailed prompt are excluded. The shared bank is
what makes the four conditions comparable: it measures the geometry the intended
mechanism needs, not the dimensions one prompt happens to name. The non-shared
checks are reported separately because different prompt conditions satisfy them by
construction.

\subsection{Evaluation and Metrics}
\label{sec:ire}

\paragraph{Independent evaluation.}
The requirement evaluator measures the model-selected STEP geometry against the
task requirements, with model and condition labels removed from the scoring
projection. Each check records its measurement and its tolerance, so a score can
be traced to a distance in millimetres or an intersection volume rather than to a
judgment.

The evaluator is separate from the feedback the model sees during a run. VEH
returns raw observations to the generating agent: distances, overlap volumes,
feature dimensions, and motion traces for the queries the agent asks, plus the
views it requests. The scoring projection applies the task's full requirement set
in a fixed offline pass, including checks the agent never queried. An agent can
therefore satisfy a requirement it never measured, and can measure something the
scoring pass does not check; the two share a geometry pipeline but not a pass
list. Scores are withheld from the generating agent.

\label{sec:metrics}
\paragraph{Metrics.}
Every check has three outcomes. It \emph{passes}, it \emph{fails}, or it is
\emph{not realized}: the submitted geometry does not contain the feature the
check measures, so no measurement exists. Let $N$ be the requirement set, $P$
the passes, and $D$ the checks that were realized, so that $P\le D\le N$.
Requirement pass rate is $\mathrm{RPR}=P/N$ and coverage is
$\mathrm{COV}=D/N$. A check that is not realized counts against the submission
exactly as a failure does, which is why $P/N$ and not $P/D$ is the headline
number: a model that omits a part has not met the requirements that part would
have satisfied.

The two metrics separate two different successes. RPR rises when a model builds
the missing feature \emph{and} sizes it correctly; coverage rises when it only
builds the feature. A gain in RPR that arrives as a gain in COV therefore means a
model produced more of the design, whereas a gain at fixed COV means it sized what
it produced correctly, and reporting RPR alone would conflate the two. In the
revision study (Sec.~\ref{sec:ablation}) the distinction vanishes, since the
starting design realizes every check and COV is 100\%. Per-task counts for both
metrics ship with the suite (Supplementary Sec.~4).

Task-mean RPR averages repeats within each task and then weights tasks equally;
with $T$ tasks the score is $\frac{1}{T}\sum_{t}\frac{1}{|R_t|}\sum_{j\in R_t}s_j$.
The drawing comparison uses $T=15$; text-track scores $\mathrm{RPR}_g$ use the 41
shared geometric checks and weight the seven families equally. Supplementary Sec.~4 gives the
check-level accounting for the controlled ablation.

\subsection{Checks and Configuration Sampling}
\label{sec:checks}

A check binds a requirement to a measurement and a tolerance, by role rather than
by index: it asks for the solid that plays the role of the cover, the feature that
plays the role of its bore, and the instance pair that plays the role of cover and
bolt, so a design that decomposes the assembly differently is still measured on the
relationship rather than on a naming convention. The measurements are those of
Secs.~\ref{sec:veh} and~\ref{sec:physical}. A standard named in a prompt
contributes a check only when the prompt supplies the values that standard implies.

Kinematic and physical checks (Sec.~\ref{sec:physical}) are bound to a CAD version
and to the same role binding as the static checks, and are reported under the same
metric. The role binding, bank composition, and protocols are in Supplementary
Sec.~3.

\subsection{Protocol}
\label{sec:protocol}

All conditions run at high reasoning effort with a three-hour active budget per
task and a 600-second limit per native operation. Programs execute in
CadQuery/OpenCASCADE, and every candidate a model builds remains selectable, so
selection is part of the task rather than an afterthought. One-shot conditions
receive the drawing tiles upfront; interactive conditions request tiles during
generation. Each comparison holds the scorer fixed. Cumulative token and wall-clock
time are reported for harness-equipped models, with cached input and reasoning
output counted once inside their parent totals.

\section{Experiments}
\label{sec:experiments}

\subsection{Setup}
\label{sec:setup}

All four models are evaluated on both tracks of the suite: GPT-5.6 Sol, GPT-6
Astra, Grok-4.7, and Opus-5.5. Programs execute in CadQuery/OpenCASCADE, and the
model selects a candidate for independent scoring. Budgets, reasoning settings,
and task allocation are given in the supplement.

Baseline is the same model under the same budget with no measurement interface:
it works from the task input, writes a program, executes it, and submits.
MechCraft differs only in the interface; the generator, the inputs, and the budget
are unchanged.

Table~\ref{tab:main} evaluates generation from task inputs. To isolate the
contribution of feedback, Table~\ref{tab:revision} starts every condition from
the same CAD and varies the feedback available after each build. All starting
features are present in the controlled study, allowing the comparison to focus
on requirement satisfaction. The generation study measures task completion,
while the controlled study measures repair and retention from a common starting
design.

\subsection{Which Feedback Carries the Gain}
\label{sec:ablation}

\begin{table}[t]
\centering\small
\caption{\textbf{Controlled feedback ablation.} Astra, all 15 drawings, three
repeats per condition (45 runs each), from a shared starting CAD: 700 of 886 checks
pass and 186 are open at the start. Columns cumulatively add geometric measurement,
rendered views, and RGR to execution feedback. Repaired and regressed count
FAIL$\to$PASS and PASS$\to$FAIL transitions from the start. Coverage is 100\% in
every condition, so the metric is accuracy alone. Bracketed intervals are task-level 95\% bootstrap intervals for execution
feedback and geometric measurement; the two subsequent cumulative
configurations are reported as point estimates.}
\label{tab:revision}
\setlength{\tabcolsep}{3pt}
\begin{tabularx}{\linewidth}{@{}Xrrrr@{}}
\toprule
Metric & Exec. & +Geom. & +Views & +RGR\\
\midrule
RPR (\%) & 78.67 & 92.55 & 94.24 & 97.40\\
95\% CI & [76.3, 81.7] & [90.6, 95.2] & --- & ---\\
Repaired & 16/186 & 141/186 & 148/186 & 170/186\\
Regressed & 19/700 & 21/700 & 13/700 & 7/700\\
Retained & 681/700 & 679/700 & 687/700 & 693/700\\
Open & 189 & 66 & 51 & 23\\
\bottomrule
\end{tabularx}
\end{table}

Execution feedback alone repairs 16 of the 186 open checks and breaks 19 that
were already passing: a model with a build loop and nothing to measure ends
roughly where it began, because the errors a compiler reports are about whether
the program runs, not whether the part is the right size.

Geometric measurement is the main effect. It repairs 141 of the 186 open checks
and leaves 66, taking RPR from 78.67 to 92.55 while breaking only two more checks
than execution feedback breaks. The two intervals do not overlap, 81.7 against 90.6, so the effect survives the
variation across tasks rather than resting on the point difference. Views bring 148 repairs and cut regressions from 21 to
13; RGR brings 170 repairs and cuts regressions to 7, leaving 23 open checks out of
886. Per-condition token, build, and wall-time medians are in Supplementary
Sec.~6. The two differ in kind: views gain 15 checks, seven more repairs and eight
fewer regressions, so they pay mostly by not losing what was already there, while
RGR gains 28, of which 22 are repairs and six are avoided regressions, so it
repairs more and breaks less at once, which is what the coupled-requirement case predicts:
a view shows one build and leaves the comparison to the model's memory, whereas RGR
returns the change keyed by part and by interface, so a revision that fixes one
interface and damages a neighboring one appears as one record.

\begin{figure*}[!t]
  \centering
  \includegraphics[width=\textwidth]{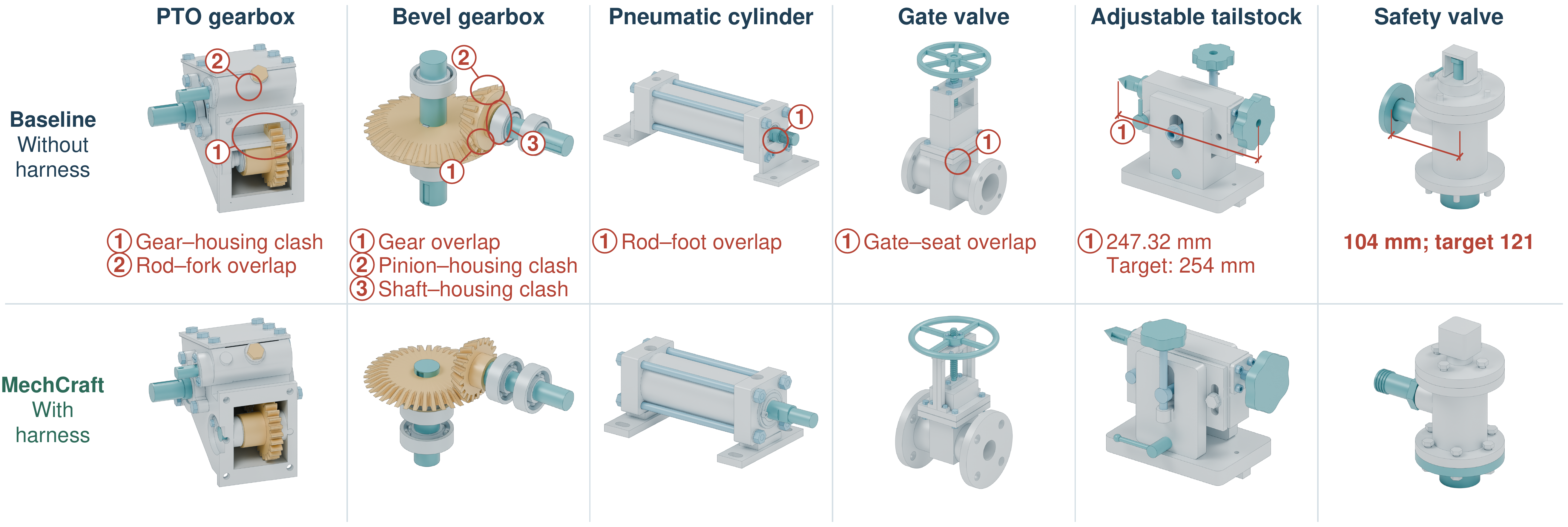}
  \caption{\textbf{Generation with and without the interface.} Columns 1--5 use
  Astra; column 6 uses Sol. Red annotations mark inter-part penetration and
  drawing-dimension violations in the baselines; the lower row shows the
  corresponding harness-generated designs. Columns 2--6 share task inputs within
  each pair. Views preserve submitted geometry and relative part positions;
  housing and covers are hidden in the bevel views. The safety-valve annotation
  marks insufficient side-outlet reach against a 121\,mm target.}
  \label{fig:cad-qualitative}
\end{figure*}

\subsection{Generation from Drawings}
\label{sec:main-results}

\begin{table}[t]
\centering\small
\caption{\textbf{Drawing-guided generation on 15 tasks.} Task-mean requirement
pass rate (\%). RPR is passes over the full requirement set, so a check on a
feature the submitted geometry does not contain counts as a failure. Pass rate
averages repeats within a task and then weights the 15 tasks equally. Gain is in
percentage points. Each cell averages three repeats per task; the mean gain is
computed from unrounded means, which is why it differs in the second decimal from
the difference of the printed row values. Mean gain over the four models is 15.18
points, 95\% CI $[12.84, 17.51]$ across models. Supplementary Sec.~4 describes
aggregation and uncertainty; per-task results are distributed with the suite.}
\label{tab:main}
\setlength{\tabcolsep}{5pt}
\begin{tabularx}{\linewidth}{@{}Xrrr@{}}
\toprule
Model & Baseline & MechCraft & Gain\\
\midrule
GPT-5.6 Sol & 23.14 & 39.32 & +16.18\\
GPT-6 Astra & 43.11 & 59.67 & +16.56\\
Grok-4.7 & 29.63 & 44.19 & +14.56\\
Opus-5.5 & 46.63 & 60.03 & +13.40\\
\midrule
Mean & 35.63 & 50.80 & +15.18\\
\bottomrule
\end{tabularx}
\end{table}

Table~\ref{tab:main} reports the drawing track. Mean pass rate rises from 35.63\%
to 50.80\%, a gain of 15.18 points (95\% CI $[12.84, 17.51]$ across the four
models). All four models improve by 13.40--16.56 points and their ordering is
unchanged, so the interface does not simply lift the strong models further from
the weak ones. Astra gains most, from 43.11\% to 59.67\%; Opus reaches the highest
final score, 60.03\%.

A harness-equipped run can query a distance, look at a view, and choose among
candidates it has already built, spending its budget on inspection rather than on
rewriting, which is the setting we target. Table~\ref{tab:main} gives the magnitude
there and Table~\ref{tab:revision} separates the components within it.

Figure~\ref{fig:cad-qualitative} shows the same difference within single
submissions: the side outlet of the safety valve reaches 104\,mm without the
harness and the specified 121\,mm with it.

\subsection{Generation from Briefs}
\label{sec:specification}

\begin{table}[t]
\centering\small
\caption{\textbf{Text-guided generation.} Equal-family $\mathrm{RPR}_g$ (\%) on
41 shared geometric checks, seven families per column, four prompt conditions.
Harness is project harness access; the four conditions share the check bank and
the scorer.}
\label{tab:specification}
\setlength{\tabcolsep}{3pt}
\begin{tabularx}{\linewidth}{@{}Xrrrr@{}}
\toprule
Model / Harness & \shortstack{Function\\only} & \shortstack{Add\\standards} & \shortstack{Detailed\\specs.} & \shortstack{Length\\control}\\
\midrule
Sol / no & 28.33 & 15.48 & 39.39 & 12.59\\
Sol / yes & 39.65 & 19.05 & 43.47 & 17.33\\
Astra / no & 51.05 & 45.34 & 67.89 & 37.59\\
Astra / yes & 52.93 & 49.01 & 69.59 & 48.40\\
Opus / no & 50.83 & 46.85 & 67.07 & 45.25\\
Opus / yes & 54.12 & 40.24 & 74.01 & 43.57\\
Grok / no & 27.82 & 25.65 & 39.22 & 26.14\\
Grok / yes & 28.33 & 26.08 & 43.40 & 26.25\\
\midrule
Mean & 41.63 & 33.46 & 55.50 & 32.14\\
\bottomrule
\end{tabularx}
\end{table}

Table~\ref{tab:specification} separates what a brief says from how long it is. The
primary contrast compares detailed specifications with the length-matched
control: the prompts have the same size and differ in whether the extra text
carries engineering content. That gap is 23.36 points on average and positive in all eight
model configurations, from 13.08 to 30.44; against the short function-only brief
the gain is 13.87 points, also positive in all eight, and the detailed prompt gives
the highest score of the four conditions in every row. Detailed prompts improve completion in every
model--harness configuration. These contrasts use the eight model--harness rows
as their units of comparison.

Length is not neutral, so the two contrasts separate its cost from the content's
value. Against the length-matched control the detailed prompt is worth 23.36
points, which is the content with prompt size held fixed; expanding the brief
without engineering content costs 9.49, so the net gain over the short brief is
13.87. Reporting both contrasts distinguishes the benefit of explicit engineering
content from the cost of additional prompt length. Adding normative
standards text lowers completion by 8.17 points and is negative in all eight
configurations. It names a standard and the
relationships it implies while leaving the numeric limits in the referenced
document, so a model is told a constraint exists without being told what it is.
That is the failure the interface prevents, arriving through the prompt instead of
the tool.

On the text track, the interface yields a mean gain of 3.06 points, with paired
differences from $-6.61$ to $+11.32$ and two negative cells. The 15.18-point gain
on drawings is consistent with a larger role for geometric feedback when task
inputs leave engineering details implicit.

\begin{figure}[t]
  \centering
  \includegraphics[width=\linewidth]{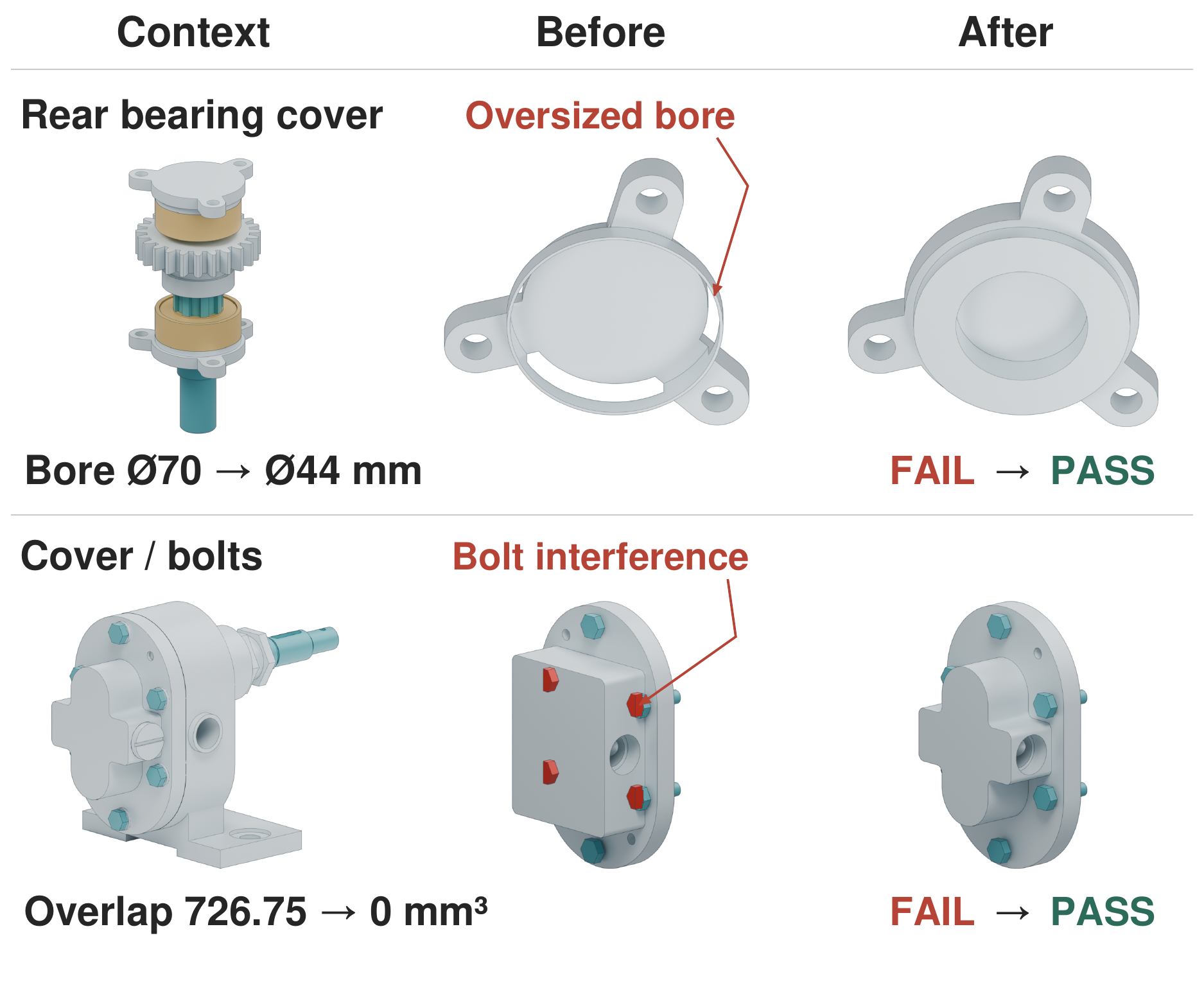}
  \caption{\textbf{Recorded revisions by Astra.} Top: an oversized ZPT35 rear-cover
  bore is corrected, restoring a continuous annular face. Bottom: ZPT25 revisions
  add bolt recesses and then round the cover boss, clearing four intersections.
  Red projects actual B-Rep intersections through occluding material; close-ups
  use identical cameras and scales.}
  \label{fig:revision-trajectories}
\end{figure}

\subsection{Motion and Mechanical Constraints}
\label{sec:motion-results}

The drawing track scores static geometry, which is what a submitted STEP file
mostly is. This study exercises the kinematic half of the suite, where the
requirement is about motion rather than shape.

Six tasks are built with the fault injected before the model runs: two mate-pose
violations, two interferences at the initial configuration, and two that occur only
along a prescribed mechanism path. The model may edit instance poses but must
preserve geometry, identities, mates, and drive states, and it is not told which
instance is faulty. Execution records alone repair five of six; status or
diagnostic observations repair all six, and all 18 artifacts preserve the required
fields. The path-interference cases are the informative ones: at the initial pose
the assembly is clear, so a static check passes and only the sampled motion
exposes the failure. A mate-synthesis study on 35 held-out AutoMate assemblies
extends this to constraint synthesis (Supplementary Sec.~7).

\subsection{Revision Trajectory}
\label{sec:revision-cases}

Figure~\ref{fig:revision-trajectories} follows two measured interface repairs. The
ZPT35 cover bore changes from 70 to 44\,mm, restoring a continuous annular face with
the cover and bearing placements retained. For ZPT25, the first revision adds bolt
recesses that clear four intersections totalling 726.75\,mm$^3$ while the
fastener-connection check still fails, and the second rounds the boss profile until
it passes. Clearing the visible intersections does not finish the repair, and the
change record shows the remaining failure is about seating rather than overlap.
Supplementary Sec.~5 gives the build-by-build records.

\section{Discussion}
\label{sec:discussion}

\paragraph{Where the gain comes from.}
Geometric measurement is the main source of improvement in the controlled study:
a design that already realizes every check gains 13.88 points when measurements
are added to execution feedback. These results compare cumulative feedback
configurations for Astra under a shared budget.

The gap between the two tracks, 15.18 points on drawings and 3.06 on briefs,
tracks how much of the requirement is left implicit. A drawing gives views and a
handful of stated dimensions, and much of what makes the result correct has to be
measured off the geometry; a detailed brief states those numbers directly. The ablation measures repair from shared starting CAD, while the generation
study measures completion from task inputs.

\paragraph{Scope of the checks.}
The suite evaluates rigid parts with idealized contacts; deformation, stress,
fatigue, and thermal response require additional physical models. Role binding
uses geometric heuristics, and unmatched required features are scored as not realized.

\section{Conclusion}
\label{sec:conclusion}
A CAD run is a sequence of builds, and MechCraft gives each one its own evidence:
observations are stored with the geometry that produced them, and revisions compare
saved versions under matched conditions, so a change to one interface shows with its
effect elsewhere.

The drawing evaluation shows gains in requirement satisfaction across all four
models. Geometric measurement drives the improvement in controlled revision;
views and aligned comparisons further reduce errors while preserving satisfied
requirements. Detailed briefs improve generation through explicit dimensions and
interface relationships, even at matched prompt length. These results support CAD
generation that checks and refines geometry against engineering requirements
throughout revision.

\label{sec:body-end}
\clearpage
\section*{LLM Usage Statement}
OpenAI Codex assisted with writing and modifying the experimental code,
editing figure layouts, and checking bibliographic metadata.
Claude Opus and Grok were used through Cursor for model experiments.
ChatGPT assisted with language polishing and manuscript organization.

{\small
\bibliographystyle{ieeenat_fullname}
\bibliography{references}
}
\end{document}

\renewcommand{\thetable}{S\arabic{table}}
\renewcommand{\thefigure}{S\arabic{figure}}
\raggedbottom
\twocolumn[{%
  \pdfbookmark[1]{Supplementary material}{supp-overview}%
  \begin{center}
    {\Large\bfseries MechCraft: Supplementary Material\par}\vspace{4pt}
    {\normalsize\MechCraftByline\par}
  \end{center}
  \vspace{4pt}
  \noindent\begin{minipage}{\textwidth}
\centering
\includegraphics[width=\linewidth]{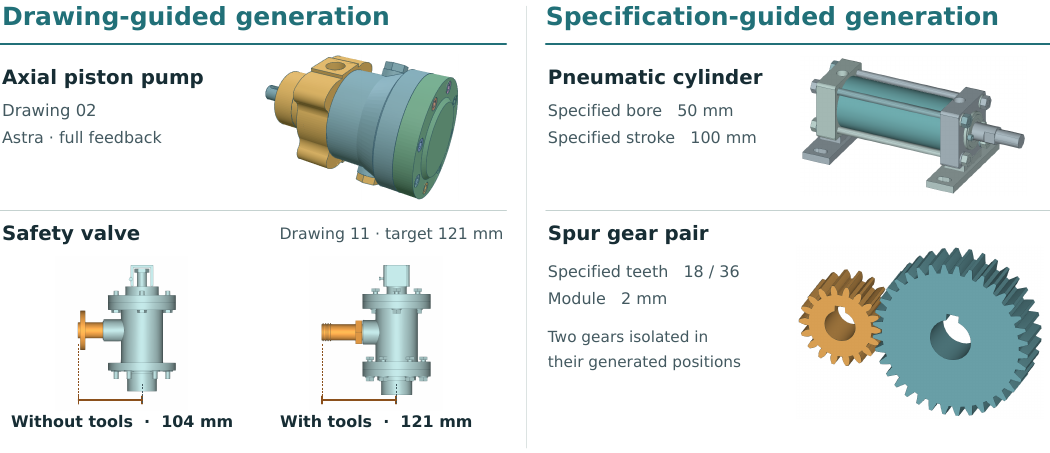}
\captionof{figure}{CAD selected from four tasks. The axial piston pump comes
from Astra Full, drawing~02, repeat~1. Two independent Sol runs on
drawing~11 give side-outlet reaches of 104 and 121\,mm (target 121\,mm);
the valve views use a common camera and scale. From detailed briefs,
Astra's cylinder passes six of six shared geometric checks. Its gear pair
passes six of seven, with housing containment failing. The gear view
isolates the two gears in their submitted positions. Overview panels are
fitted independently.}
\label{fig:opening-gallery}
\end{minipage}\par\vspace{0.6em}

  \smallskip
  {\noindent\small\begin{minipage}[t]{.48\textwidth}
    \textbf{Contents}\par\smallskip
    \contentsentry{sec:tasks}{Drawing tasks and requirements}
    \contentsentry{sec:prompts}{Prompts and shared requirements}
    \contentsentry{sec:protocol}{Evidence and evaluation protocols}
    \contentsentry{sec:results}{Generation and revision results}
  \end{minipage}\hfill
  \begin{minipage}[t]{.48\textwidth}
    \vphantom{\textbf{Contents}}\par\smallskip
    \contentsentry{sec:cases}{Generated CAD and recorded revisions}
    \contentsentry{sec:cost}{Resources and reproduction}
    \contentsentry{sec:support}{Supporting assembly studies}
    \visualentry{fig:supp-generated-assemblies}{Generated assemblies}
  \end{minipage}\par}
  \vspace{8pt}
}]

Section~\ref{sec:main-table-reconstruction} gives the arithmetic behind main Tables~2--4. Section~\ref{sec:cases} reports outlet measurements for the safety-valve task in main Fig.~3 and follows the two revisions in main Fig.~4. Figure~\ref{fig:part-cost} relates drawing size to build attempts and token use.

\appendix
\renewcommand{\thesection}{\arabic{section}}
% --- tasks ---
\section{Drawing Tasks and Requirements}
\label{sec:tasks}

\subsection{Generated object and task inputs}
The drawing track asks the agent to turn an engineering drawing into an editable
CAD program specifying part geometry and instance placements. The 15 tasks use
source-resolution tiles from the Hard split of MechVQA~\cite{kou2026mechvqa}.
A drawing may show several instances of the same part. The evaluator measures the
resulting geometry against the drawing requirements, so different programs or
part decompositions can satisfy the same task. In the shared-start experiments,
the agent also receives a CAD candidate to revise. Section~\ref{sec:support}
describes the separate studies that supply existing AutoMate parts.

\subsection{Requirement records}
In the notation of the main paper, a requirement $r_j=(\Omega_j,f_j,I_j)$
specifies which geometric evidence to select, how to measure it, and which
values satisfy the requirement. Each record identifies the task, the source
of the requirement, the participating features or roles, and the units.
For a dimensioned bore, the drawing supplies the target and tolerance and
the evaluator measures a cylindrical face on the submitted part. A fastener
check instead identifies three roles and measures whether the fastener crosses
the cover and enters the receiving body.

\paragraph{Requirement sources.}
Drawing annotations supply dimensions, fits and datum relations. Other
requirements are derived from the views, including containment and the
relationship between mating features. The record identifies the measurements
used to derive a quantity and documents the source of any evaluator-specified
bound.

\paragraph{Applicability.}
Each task and evaluator version has a fixed requirement set. A missing part
keeps its applicable checks in the denominator. The fifteen contracts used
for the archived drawing studies in Table~\ref{tab:drawing-bank} contain 931
records. Before evaluation, 801 were included in the scored bank and 130
excluded. The exclusions cover manufacturing or operating qualifications,
composite requirements represented by other items, limits of source evidence
or task scope, and cosmetic details. The index identifies each record's
category, inclusion status and source contract, with the reason for each
exclusion.

\begin{table*}[t]
\centering\small
\caption{Requirement counts for the 15 archived drawing contracts. Each row gives the applicable dimensional, structural, assembly and functional checks for one output. Drawings 01, 02, 03 and 07 contribute 238 checks per repeat in the separate four-drawing revision study. Names are English translations of the archived contracts.}
\label{tab:drawing-bank}
\setlength{\tabcolsep}{4pt}
\begin{tabularx}{\textwidth}{@{}Yrrrrr@{}}
\toprule
Drawing & Dim. & Struct. & Asm. & Func. & $N$\\
\midrule
01 -- Power take-off gearbox (ZPT35) & 39 & 1 & 4 & 3 & 47\\
02 -- Axial piston pump & 24 & 30 & 5 & 6 & 65\\
03 -- Spur-gear reducer & 33 & 33 & 6 & 2 & 74\\
04 -- Horizontal pump & 26 & 22 & 6 & 3 & 57\\
05 -- Worm gearbox & 17 & 22 & 4 & 4 & 47\\
06 -- Vane pump & 28 & 29 & 3 & 3 & 63\\
07 -- Gear oil pump & 24 & 20 & 4 & 4 & 52\\
08 -- Directional valve & 13 & 20 & 6 & 4 & 43\\
09 -- Piston pump & 17 & 17 & 6 & 4 & 44\\
10 -- Butterfly valve & 18 & 14 & 4 & 5 & 41\\
11 -- Safety valve & 16 & 18 & 5 & 4 & 43\\
12 -- Adjustable center support & 25 & 33 & 8 & 5 & 71\\
13 -- Tailstock & 26 & 27 & 5 & 5 & 63\\
14 -- Ball valve & 13 & 20 & 6 & 4 & 43\\
15 -- Milling cutter head & 17 & 22 & 5 & 4 & 48\\
Total & 336 & 328 & 77 & 60 & 801\\
\bottomrule
\end{tabularx}
\end{table*}

Within this bank, drawings 01, 02, 03 and 07 contribute 238 requirements per
repeat, giving 476 check instances per eight-session condition in the frozen
revision study. Section~\ref{sec:main-table-reconstruction} gives the separate
886-check allocation reported in main Table~2. The private task companion
contains the archived wording, inclusion flags, and recorded target values and
tolerances for the fifteen contracts.

\subsection{Feature association and geometric qualification}
The evaluator uses role bindings to locate candidate solids and features, then
measures the submitted B-Rep. For a shaft and its seat, for example, it must
identify the cylindrical face in the specified axial region even if several
coaxial faces have similar diameters. A result records the solids, features,
configuration and geometric type used for the measurement. When the intended
feature cannot be identified or measured, the evaluator records the reason.

\paragraph{Global and local checks.}
An interface measurement tests the participating features. A whole-assembly
interference check covers the specified instance pairs. Section~\ref{sec:cases}
illustrates how a repaired local dimension and an unresolved assembly-wide
intersection check can occur in the same build.

\subsection{Frozen task identity}
The source index links anonymous study and artifact identifiers to SHA-256
digests for the drawings, requirements, CAD source and selected geometry. Each
comparison fixes the drawing content, applicable requirements and evaluator
version across its selected artifacts.

% --- prompts ---
\section{Prompt Conditions and Shared Requirements}
\label{sec:prompts}

\subsection{Seven families and four information conditions}
The text track contains gate valves, ball valves, butterfly valves, pneumatic
cylinders, hydraulic cylinders, spur gears, and bevel gears. Each family has four
prompt conditions, yielding 28 task inputs. The conditions vary the engineering
information made explicit in the request while retaining the intended artifact
family.

\textbf{Function only} states the intended function and motion.
\textbf{Add standards} identifies relevant standards and design relationships.
\textbf{Detailed specifications} supplies dimensions, a component list and
interface relationships. \textbf{Length control} expands the functional brief
with general design instructions, holding its engineering content fixed.

\begin{table}[t]
\centering\small
\caption{Text-track families and common geometric checks. Nominal specifications
identify the families; their visibility depends on the prompt condition. Cylinder
dimensions are bore $\times$ stroke in mm. Gear module is in mm.}
\label{tab:text-families}
\setlength{\tabcolsep}{3pt}
\begin{tabularx}{\linewidth}{@{}lYr@{}}
\toprule
Family & Nominal specification & Checks\\
\midrule
Gate valve & DN40, PN16 & 5\\
Ball valve & DN50, PN16 & 4\\
Butterfly valve & DN100, PN16 & 6\\
Pneumatic cylinder & $50\times100$ & 6\\
Hydraulic cylinder & $50\times100$ & 6\\
Spur gears & $m_n=2$, $z=18/36$ & 7\\
Bevel gears & $m_e=3$, $z=20/40$ & 7\\
\midrule
Total & & 41\\
\bottomrule
\end{tabularx}
\end{table}

\subsection{Shared geometric checks}
The rubric contains 21 structural and 61 geometric checks. The geometric set
comprises 41 common checks, eight functional-goal checks, ten
specification-dependent checks and two derived quantities. For all four prompt
conditions, a design is scored against the same four to seven common checks for
its family (Table~\ref{tab:text-families}). A specification unique to one prompt
is scored separately from this comparison.

\subsection{Prompt length and information exposure}
Main Table~4 compares detailed specifications with a length-matched control within each family. We matched the Chinese prompts by character count. The function-only brief provides a second comparison with a shorter request.

Table~\ref{tab:prompt-lengths} gives lengths for the 28 Chinese-language
requests in the historical text archive. Counts include spaces and punctuation. Detailed and control requests differ by 0--25
characters. The largest gap is 25 of 309 characters (8.09\%) for spur gears.
The private task companion groups the four requests and the shared scoring
rules by family.

\begin{table*}[t]
\centering\small
\caption{Measured lengths of the 28 text inputs in Unicode characters, including spaces and punctuation. These Chinese-language prompts are approximately character-matched, not exactly word- or model-token-matched. Difference is control minus detailed.}
\label{tab:prompt-lengths}
\setlength{\tabcolsep}{4pt}
\begin{tabularx}{\textwidth}{@{}Yrrrrr@{}}
\toprule
Family & Func. & Std. & Detail & Control & $\Delta$\\
\midrule
Gate valve & 96 & 197 & 356 & 352 & -4\\
Ball valve & 87 & 196 & 354 & 343 & -11\\
Butterfly valve & 85 & 212 & 361 & 341 & -20\\
Pneumatic cylinder & 98 & 202 & 277 & 273 & -4\\
Hydraulic cylinder & 103 & 203 & 293 & 278 & -15\\
Spur gears & 109 & 180 & 309 & 284 & -25\\
Bevel gears & 111 & 178 & 286 & 286 & +0\\
\bottomrule
\end{tabularx}
\end{table*}

\subsection{Unit of analysis}
We score each output on its family's common checks and give the seven
families equal weight in the reported mean. Within a model and tool setting, comparisons
pair the same family across prompt conditions. Missing or unqualified CAD
keeps its original task slot and denominator. The archive identifies original
deliveries and subsequently qualified recoveries separately.

% --- protocol ---
\section{Evidence Interfaces and Evaluation Protocols}
\label{sec:protocol}

\subsection{Candidate state and observation identity}
VEH executes the CAD program, exports the part geometry, reads the exported STEP
solids, and applies their instance placements. The observation object is this
executed candidate. A saved candidate retains its source and part layout together
with the records produced from it. The selected final refers to a saved candidate;
editing source code without executing it does not create measured geometry.

An observation is identified by the candidate and the measurement conditions.
For a static pair query, those conditions include the instance pair and the
quantity being measured. For a sampled study they also include the study,
duration, sample count, and frame index. A source or geometry hash identifies the
bytes from which the observation was obtained. The saved result remains associated
with those bytes after subsequent edits. New geometry requires new observations
for the affected predicates.

\begin{table}[t]
\centering\small
\caption{Information needed to interpret a version-bound observation. The table
describes the evidence contract; serialized field names are retained in the
machine-readable source records.}
\label{tab:receipt-fields}
\setlength{\tabcolsep}{3pt}
\begin{tabularx}{\linewidth}{@{}p{2.15cm}Y@{}}
\toprule
Information & Interpretation\\
\midrule
Candidate identity & Source, geometry, placements, and the saved version that produced the observation.\\
Geometric subject & Part/instance identifiers, feature or role binding, and relevant instance pair.\\
Measurement & Quantity, units, value, and geometric witness where available.\\
Conditions & Configuration; for motion, study and sampling key; for physics, operator and solver settings.\\
Qualification & Whether evidence is sufficient for the predicate; unresolved reason when it is not.\\
Comparison & Baseline and current identities, matched keys, and unmatched observations.\\
\bottomrule
\end{tabularx}
\end{table}

\paragraph{Part geometry and placements.}
The geometry of a part and the placement of an instance are separate state.
Reusing an unchanged STEP part preserves its local solid, while moving an
instance changes relationships to neighboring solids. This distinction matters
for both measurement and comparison: a center-distance repair may change no
local shape, yet invalidate earlier clearance evidence. A repeated part may have
several instance-level relationships, each of which must retain its own pair
identity.

\subsection{Geometric observations and revision comparisons}
Distances, intersection volumes, dimensions, and cylindrical features are
measured on read-back solids. A zero distance does not distinguish touching from
overlap, so distance and intersection volume are retained as different
observations. A minimum-clearance requirement uses a lower distance bound; an
interference check uses an overlap-volume predicate and its declared numerical
tolerance. A fit measurement also requires an axial region in which the relevant
cylindrical features interact.

RGR compares saved candidate records by part and instance identifiers. It reports
additions, removals, and changed observations. Repeated queries are compared with
a compatible earlier query or an explicitly selected baseline. A stable identifier keeps a moving instance linked to its earlier placement.
Removed or repurposed identifiers appear as unmatched or changed records.

For a pair $\{i,j\}$ at a sampled configuration, the comparison key contains
the study and sampling conditions. A matched key supplies the earlier and current
measurements, for example
\begin{equation}
 \begin{aligned}
 C_{a\rightarrow b}(q)&=\bigl(y_a(q),y_b(q)\bigr),\\
 y_t(q)&=\bigl(d_t(q),w_t(q)\bigr).
 \end{aligned}
\end{equation}
The comparison reports unmatched samples separately and distinguishes a newly
qualified measurement from a numerical change on a matched sample.

\begin{figure*}[t]
\centering
\includegraphics[width=\linewidth]{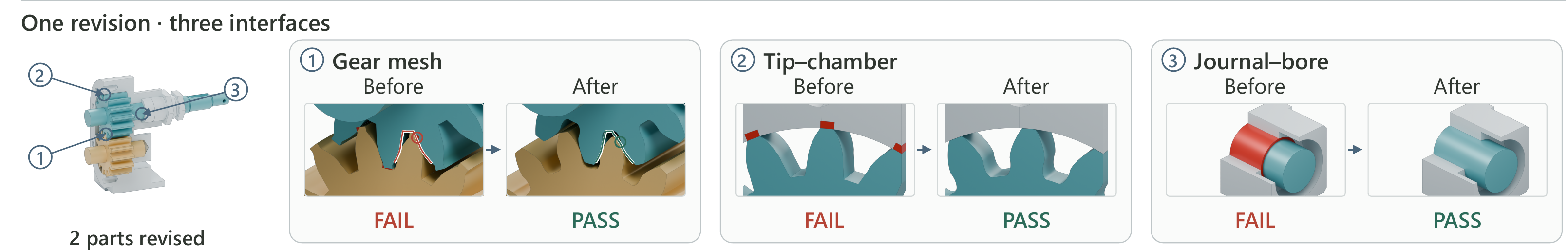}
\caption{Three interfaces in the gear-pump illustration from main Fig.~2.
Each before/after pair depicts the same interface across one coordinated edit of
the two gear shafts. The labels belong to the constructed method example.}
\label{fig:three-interfaces}
\end{figure*}

\paragraph{One edit observed at three interfaces.}
Figure~\ref{fig:three-interfaces} enlarges the lower panel of main Fig.~2.
The gear-mesh pair concerns engagement between the two gears. The tip--chamber
pair concerns the tooth envelope relative to the housing, and the journal--bore
pair concerns the shaft relative to its seat. Revising the two gear shafts affects
all three interface types. A version comparison therefore needs both the part
identities and the relationship being measured. The two recorded Astra repairs
in Sec.~\ref{sec:cases} show how to apply this distinction to measured builds;
there the cover can clear its neighboring fasteners one build before the
seating check passes.

\paragraph{Feedback available in each condition.}
The geometry-only condition gives the agent access to individual saved
measurements. RGR also aligns observations across builds and presents their
changes together.

\subsection{Scoring states and fixed denominators}
\label{sec:metrics}
Following the main paper, $\RPR=P/N$ and $\COV=D/N$, where $N$ is the fixed number of applicable requirements, $P$ the number passed, and $D$ the number realized. A missing required feature stays in the denominator and earns no pass.

For the archived checks, the evaluator counts a check toward $D$ when it can verify satisfaction (\PASS{}) or establish a counterexample (\FAIL{}). It records \UNKNOWN{} when the required geometry is missing, the feature association is ambiguous, or the measurement cannot be qualified. With $F$ failures and $U$ unresolved checks, $N=P+F+U$ and $D=P+F$. The reason recorded for each \UNKNOWN{} distinguishes a missing feature from an unavailable measurement.

\paragraph{Delivery and whole-task outcomes.}
Valid-delivery rate (VR) concerns execution, export, and read-back of the selected
artifact. Read-back requires nonempty valid solids with positive finite volume.
Warning-bearing geometry may meet this validity condition while retaining its
transfer warning. Task success (TSR) requires all applicable engineering checks
to pass. A program that terminates normally, a valid STEP delivery, a high partial
RPR, and a completely passing task are distinct outcomes.

\paragraph{Transitions during revision.}
The transition ledger distinguishes \FAIL{}$\rightarrow$\PASS{} repair,
\UNKNOWN{}$\rightarrow$\PASS{} newly verified satisfaction,
\PASS{}$\rightarrow$\FAIL{} regression, and
\PASS{}$\rightarrow$\UNKNOWN{} evidence loss. Each transition is counted against the number of checks in its initial state.
A change to \UNKNOWN{} records the loss of a qualified judgment. The ledger also
retains transitions back to an earlier geometry.

\subsection{Independent evaluation and version separation}
The independent evaluator measures the selected STEP geometry using its
placements and declared role bindings. It receives an anonymous projection
that omits model and condition labels, generation code and session records. Tables~\ref{tab:drawing-bank} and~\ref{tab:text-families} give the applicable checks by drawing and by design family.

In the frozen 48-session revision study, agents received the original
bearing-seat and cover-pilot feedback. We scored all 48 final artifacts
with corrected feature selectors in \sourceid{cover-pilots-v6-20261116},
holding criterion identities and thresholds fixed. The source index identifies
both the model-visible implementation and the offline scorer.

\paragraph{Measurement qualification.}
The nominal-datum and cover-pilot operators each passed fifteen analytic
controls covering positive and negative geometries, nearby decoy features,
rigid transforms and STEP round trips. The text-functional review includes
22 applicable controls. Its pressure-cavity operator failed an enclosure-fault
control, so its affected predicates remain unresolved.

\paragraph{Resuming a geometric check.}
For two submitted assemblies, resuming an interrupted collision check reproduced the continuous-run judgments for all 666 and 1,326 instance pairs, respectively. The companion validation records include the original stale-evidence test and its independent rerun.

\subsection{Shared-start allocation and feedback controls}
\label{sec:revision-protocol}
The completed shared-start study contains 48 GPT-6 Astra sessions at high
reasoning effort. Drawings 01, 02, 03, and 07 each have two independent sessions
per condition. The four whole-program feedback conditions start from identical
prepared CAD bytes within a drawing. The two retention conditions share a separate component-based starting
candidate for each drawing.

\begin{table*}[t]
\centering\small
\caption{Frozen 48-session shared-start protocol. Each row contains four drawings
and two repeats, eight sessions total. Comparing G with its no-view variant
isolates the availability of generated views.}
\label{tab:revision-arms}
\setlength{\tabcolsep}{5pt}
\begin{tabularx}{\textwidth}{@{}lYYYY@{}}
\toprule
Condition & Geometry/acceptance evidence & Candidate views & Automatic comparison & Editing/retention\\
\midrule
E & Hidden & Hidden & Hidden & Whole-program\\
G & Single-version & Available & Hidden & Whole-program\\
F & Single-version & Available & Available & Whole-program\\
G without views & Single-version & Hidden & Hidden & Whole-program\\
Explicit lock & Available & Available & Available & Unlock required to edit protected parts\\
Advisory retention & Available & Available & Available & Edits invalidate affected evidence\\
\bottomrule
\end{tabularx}
\end{table*}

Every session has 10,800 active seconds including provider waits and tool
execution, with at most 600 seconds per native operation or the remaining
budget. There is no cumulative token or build cap. The configured context
allowance is 272,000 tokens, with compaction at 196,608 and a 4,000-token tool
output limit. All arms retain original drawings, requirements, and candidate
selection. The experiment's selection policy permits a built, readable, valid
STEP artifact with pinned assessments to be selected despite warnings or
incomplete engineering evidence; the independent score retains those findings.

The first 32 sessions rotate G, F, E, and G without views across drawings, with
the order reversed for the second repeat. The retention conditions also reverse
order between repeats. The first 36 sessions ran serially and the final twelve
ran as six matched retention pairs. All artifacts were scored serially.

\paragraph{Feedback control.}
Execution-only feedback contains export and read-back errors and warnings.
Each condition applies its feedback settings to builds, archived reads,
sampled measurements, regression warnings and recovery summaries. The
view-free condition preserves the input drawing and omits generated views.

\subsection{Additional from-scratch generation protocol}
\label{sec:new-protocol}
The additional protocol allocates sixty fresh GPT-6 Astra sessions at high
reasoning effort across fifteen drawings, two feedback conditions (G and Full),
and two independent repetitions. Every session starts with an empty source,
candidate, receipt, and measurement state. The input contains all original
overview and detail tiles, the drawing requirements, and the same program
format contract. It supplies no historical CAD program, geometry, or initial
candidate. The agent writes a complete CadQuery program producing named local
part solids and an explicit list of their instance placements.

Both conditions expose execution, current geometric and engineering findings,
generated-candidate views, and individual archived receipts. The agent can save,
read, revise, build, and review candidates and explicitly select any checked
candidate. Full additionally exposes the comparison tools
\sourceid{compare\_receipts} and \sourceid{read\_changes}, baseline arguments,
and the separate RGR fields. Version comparisons can also arrive directly in
build and review feedback, without a separate comparison-tool call. A build
can name a baseline or use the latest previously built receipt by default;
review feedback includes saved-receipt regression and evidence-loss findings.
Both conditions use the same ranking and truncation rules for current findings.
Full delivers the comparison alongside that shared summary.

The tool log records 49 clock calls in 34 original sessions and four in two replacement sessions. Four discovery calls returned empty inventories. The unanswered user-input call in drawing~15, Full repeat~2, accounts for the protocol fault in Table~\ref{tab:generation60-summary}.

Each session has 10,800 active seconds including provider waiting and tool
execution, at most 600 seconds per native operation or the remaining budget,
272,000 context tokens, compaction at 196,608 tokens, and a 4,000-token tool
output limit. There is no cumulative token or build limit. Up to four sessions
with separate CAD workspaces can run concurrently, at most two per condition. The dispatch list
alternates arm order across drawing identities and reverses it for the second
repeat. Infrastructure, identity, or protocol faults stop new dispatch. The
protocol has no quality-based rerun, model fallback, or implicit promotion of
the last built artifact to the final submission.

The primary comparison is Full minus G in final RPR, averaging the two
repetitions within each drawing and then weighting all fifteen drawings
equally. Coverage, delivery, complete-task outcomes, builds, elapsed time,
and token use are reported as accompanying measures.

The evaluator retains the 801 applicable requirements in
Table~\ref{tab:drawing-bank}, giving 1,602 check instances per arm over two
repeats. Drawing 12's reference asset is unavailable, so its affected check 12-A01
remains in the denominator as \UNKNOWN{}. The record identifies the first and
last executed builds and the build explicitly selected for submission. An
unsubmitted final leaves delivery unresolved.

The source index identifies the protocol as
\sourceid{astra-generation60-v1}, its current-summary policy as
\sourceid{current-only-summary-v1}, and its separate generation evaluator.
The frozen code, input tiles, contracts, and available reference assets are
identified by their digests. Reference STEP files are host-evaluator assets;
the model-input manifests contain images, requirements, and metadata but no
STEP files. The model-visible implementation uses
\sourceid{design-evidence-v4}; its results retain a separate cohort from the
frozen shared-start study in Sec.~\ref{sec:revision-protocol}.

\subsection{Separate replacement allocation}
\label{sec:replacement-protocol}
The replacement plan specified three interrupted targets: drawing~01 Full repeat~1, drawing~03 G repeat~1, and drawing~03 Full repeat~2. Each fresh session generated CAD from the original input with the same model, feedback, scoring criteria and three-hour budget. Table~\ref{tab:replacements3-results} reports the selected submissions.

\subsection{Aggregation and uncertainty}
For task $t$, repeated runs are averaged before averaging tasks. If $n_t$ is the
number of repeats and $s_{tr}=P_{tr}/N_t$, the equal-task score is
\begin{equation}
 \overline{s}=\frac{1}{T}\sum_{t=1}^{T}
 \left(\frac{1}{n_t}\sum_{r=1}^{n_t}s_{tr}\right).
\end{equation}
The pooled ratio $\sum_{tr}P_{tr}/\sum_{tr}N_t$ weights each task in
proportion to its number of check instances.

Paired contrasts use the same task identities and average repetitions within
each task before computing the difference. The fifteen-drawing historical and
additional-generation comparisons, four-drawing revision comparisons, and
seven-family text comparisons use 100,000 paired bootstrap resamples with seed
20261118. Resampling units are drawing identities or text families; intervals
use linear percentile interpolation at 2.5 and 97.5 percent and are unadjusted
for multiple comparisons. The additional-generation interval requires both
repeats in both conditions for all fifteen drawings.

The intervals summarize variation among the observed tasks at the recorded
model and budget. The 35-case supporting mate study uses the case-clustered
procedure in Sec.~\ref{sec:support}.

% --- results ---
\section{Additional Generation and Revision Results}
\label{sec:results}

\subsection{Supplementary studies}
Table~\ref{tab:study-scope} identifies the drawings, model sessions and
selected CAD artifacts used in each supplementary study. Generation starts
from a task input. In the revision studies, the model edits a specified
starting program. The loaded replay evaluates the selected gear geometry.

\subsection{Calculations for main Tables 2--4}
\label{sec:main-table-reconstruction}
The calculations below use the values printed in main Tables~2--4. \hyperref[plate:main-table-2]{Table~2} reports repairs and regressions from shared starting CAD. \hyperref[plate:main-table-3]{Table~3} averages drawing scores within each model. \hyperref[plate:main-table-4]{Table~4} compares prompt conditions within each model and tool setting. The source index is \sourceid{manuscript-tables.json}.

\phantomsection\label{plate:main-table-values}\phantomsection\label{plate:main-table-2}
\paragraph{Main Table 2. Shared-start checks.}
The shared start passes 700 of 886 checks (79.01\%), leaving 186 open.
\par\smallskip\noindent\begin{minipage}{\linewidth}\centering\small\setlength{\tabcolsep}{4pt}
\begin{tabular}{@{}lrrr@{}}
\toprule
Feedback & Final passes & Open & Pooled pass (\%)\\
\midrule
Exec. & 697 & 189 & 78.67 \\
+Geom. & 820 & 66 & 92.55 \\
+Views & 835 & 51 & 94.24 \\
+RGR & 863 & 23 & 97.40 \\
\bottomrule
\end{tabular}
\end{minipage}\par\smallskip

For each condition, the final number of passes is $700-\mathrm{regressed}
+\mathrm{repaired}$. Dividing by 886 reproduces the four printed percentages.
The printed counts give 697 passes for execution feedback. Adding views to
geometric measurement accounts for 15 more passes (seven more repairs and eight fewer regressions).
Adding RGR accounts for a further 28 (22 more repairs and six fewer regressions).

The four percentages above follow directly from the pooled check counts. For task-level reporting, the main paper averages repeats within drawings and weights the 15 drawings equally. Its 95\% bootstrap intervals are $[76.3,81.7]$ for execution feedback and $[90.6,95.2]$ for geometric measurement. These are intervals for the individual conditions. Section~\ref{sec:shared-start-resources} gives the scope of the resource measurements.

\phantomsection\label{plate:main-table-3}
\paragraph{Main Table 3. Drawing scores.}
Main Table~3 first averages three repeats within each drawing and condition, then weights the 15 drawings equally. The main paper computes gains before rounding the displayed means.
\par\smallskip\noindent\begin{minipage}{\linewidth}\centering\small\setlength{\tabcolsep}{4pt}
\begin{tabular}{@{}lrrr@{}}
\toprule
Model & Baseline (\%) & MechCraft (\%) & Gain (pp)\\
\midrule
Sol & 23.14 & 39.32 & +16.18 \\
Astra & 43.11 & 59.67 & +16.56 \\
Grok & 29.63 & 44.19 & +14.56 \\
Opus & 46.63 & 60.03 & +13.40 \\
\midrule
Mean & 35.63 & 50.80 & +15.18 \\
\bottomrule
\end{tabular}
\end{minipage}\par\smallskip

The printed model gains are 16.18, 16.56, 14.56 and 13.40 percentage points,
with a mean of 15.175. Applying
$\bar g\pm t_{.975,3}\,s_g/\sqrt{4}$ with $t_{.975,3}=3.18245$ gives
$[12.84,17.51]$. The four model gains are the observations for this
interval.

\phantomsection\label{plate:main-table-4}
\paragraph{Main Table 4. Prompt contrasts.}
The four prompts are function only ($F$), add standards ($S$), detailed specifications ($D$) and length control ($L$). Differences are in percentage points.
\par\smallskip\noindent\begin{minipage}{\linewidth}\centering\small\setlength{\tabcolsep}{4pt}
\begin{tabular}{@{}llrrrr@{}}
\toprule
Model & Tools & $D-L$ & $D-F$ & $L-F$ & $S-F$\\
\midrule
Sol & no & +26.80 & +11.06 & -15.74 & -12.85 \\
Sol & yes & +26.14 & +3.82 & -22.32 & -20.60 \\
Astra & no & +30.30 & +16.84 & -13.46 & -5.71 \\
Astra & yes & +21.19 & +16.66 & -4.53 & -3.92 \\
Grok & no & +13.08 & +11.40 & -1.68 & -2.17 \\
Grok & yes & +17.15 & +15.07 & -2.08 & -2.25 \\
Opus & no & +21.82 & +16.24 & -5.58 & -3.98 \\
Opus & yes & +30.44 & +19.89 & -10.55 & -13.88 \\
\bottomrule
\end{tabular}
\end{minipage}\par\smallskip

Detailed specifications exceed the length control by 13.08 to 30.44
percentage points across eight model and tool settings. The differences
from the rounded cells average 23.365 points, consistent with the reported
23.36. Relative to the function-only brief, the average differences are
$+13.8725$ points for detailed specifications, $-9.4925$ for the length
control and $-8.17$ for standards text. The 16 within-model, within-prompt
harness differences range from $-6.61$ to $+11.32$ points, with a mean of
$+3.05875$ and two negative values.

\paragraph{Units in the source index.}
The source index lists 180 planned sessions for main Table~2, 360 for main Table~3, and 224 family scores for main Table~4. It identifies companion runs by study but does not link individual runs to the printed cells (\sourceid{main-allocation-guide.md}).

\begin{table*}[t]
\centering\small
\caption{Supplementary studies and units of observation. Each repeat denotes an
independent model session. Each numerical replay evaluates a fixed CAD artifact.}
\label{tab:study-scope}
\setlength{\tabcolsep}{5pt}
\begin{tabularx}{\textwidth}{@{}YllY@{}}
\toprule
Study & Allocation & Slots & Observation\\
\midrule
Additional drawing generation & 15 tasks $\times$ 2 conditions $\times$ 2 repeats & 60 & Empty CAD state; explicit final selection and fixed budgets\\
Separate replacements & 3 interrupted targets $\times$ 1 fresh session & 3 & Independent cohort; original interrupted records retained\\
Historical drawing generation & 15 tasks $\times$ 4 models $\times$ 2 tools & 120 & One archived record per cell, workflow-specific budgets\\
Historical Sol/Astra text & 7 families $\times$ 4 prompts $\times$ 2 models $\times$ 2 tools & 112 & Archived item assessments, fixed 41-check bank\\
Additional Opus text archive & 7 families $\times$ 4 prompts & 28 & No tools, medium effort, one-hour limit\\
Shared-start CAD revision & 4 drawings $\times$ 6 conditions $\times$ 2 repeats & 48 & Same start within comparison; independent v6 final scoring\\
UNKNOWN-visibility probe & 2 drawings $\times$ 2 conditions & 4 & Two new sessions and two retained historical controls\\
Controlled physical revision & 1 mixed seed $\times$ 2 conditions $\times$ 2 repeats & 4 & Selected CAD, three numerical replay settings\\
Natural physical revision & 2 model seeds $\times$ 2 conditions $\times$ 2 repeats & 8 & Seven selected artifacts; one infrastructure error\\
\bottomrule
\end{tabularx}
\end{table*}

\subsection{From-scratch generation on 15 drawings}
\label{sec:new-results}
\begin{table*}[t]
\centering\small
\caption{Outcomes of the 60 original drawing-generation sessions. I denotes an interruption before submission. Q denotes a protocol fault that made the session ineligible for grading.}
\label{tab:generation60-summary}
\setlength{\tabcolsep}{4pt}
\begin{tabularx}{\textwidth}{@{}Yrrrrrr@{}}
\toprule
Condition & Allocated & Started & Graded & I & Q & Unstarted\\
\midrule
G & 30 & 30 & 29 & 1 & 0 & 0\\
Full & 30 & 30 & 27 & 2 & 1 & 0\\
Total & 60 & 60 & 56 & 3 & 1 & 0\\
\bottomrule
\end{tabularx}
\par\smallskip\raggedright\footnotesize The prespecified 15-drawing comparison and its 13-drawing sensitivity analysis each have missing grades. Neither has a complete paired estimate.
\end{table*}
\begin{table*}[t]
\centering\small
\caption{Recorded outcomes for every allocated drawing, condition and repeat. Each scored cell gives P/F/U on the first line and RPR (percent) on the second. N is the fixed bank per run. I and Q are missing outcomes, with no zero or all-UNKNOWN imputation.}
\label{tab:generation60-tasks}
\setlength{\tabcolsep}{4pt}
\begin{tabularx}{\textwidth}{@{}lrZZZZ@{}}
\toprule
Drawing & $N$ & G repeat 1 & G repeat 2 & Full repeat 1 & Full repeat 2\\
\midrule
01 & 47 & \shortstack[r]{31/0/16\\(66.0)} & \shortstack[r]{35/0/12\\(74.5)} & I & \shortstack[r]{33/0/14\\(70.2)}\\
02 & 65 & \shortstack[r]{28/0/37\\(43.1)} & \shortstack[r]{27/0/38\\(41.5)} & \shortstack[r]{26/1/38\\(40.0)} & \shortstack[r]{27/0/38\\(41.5)}\\
03 & 74 & I & \shortstack[r]{35/0/39\\(47.3)} & \shortstack[r]{35/0/39\\(47.3)} & I\\
04 & 57 & \shortstack[r]{44/0/13\\(77.2)} & \shortstack[r]{45/0/12\\(78.9)} & \shortstack[r]{43/1/13\\(75.4)} & \shortstack[r]{44/0/13\\(77.2)}\\
05 & 47 & \shortstack[r]{36/0/11\\(76.6)} & \shortstack[r]{36/0/11\\(76.6)} & \shortstack[r]{36/0/11\\(76.6)} & \shortstack[r]{36/0/11\\(76.6)}\\
06 & 63 & \shortstack[r]{32/0/31\\(50.8)} & \shortstack[r]{32/0/31\\(50.8)} & \shortstack[r]{32/0/31\\(50.8)} & \shortstack[r]{32/0/31\\(50.8)}\\
07 & 52 & \shortstack[r]{47/0/5\\(90.4)} & \shortstack[r]{44/2/6\\(84.6)} & \shortstack[r]{44/1/7\\(84.6)} & \shortstack[r]{45/1/6\\(86.5)}\\
08 & 43 & \shortstack[r]{31/0/12\\(72.1)} & \shortstack[r]{30/0/13\\(69.8)} & \shortstack[r]{31/0/12\\(72.1)} & \shortstack[r]{30/0/13\\(69.8)}\\
09 & 44 & \shortstack[r]{32/0/12\\(72.7)} & \shortstack[r]{31/0/13\\(70.5)} & \shortstack[r]{30/0/14\\(68.2)} & \shortstack[r]{31/0/13\\(70.5)}\\
10 & 41 & \shortstack[r]{27/1/13\\(65.9)} & \shortstack[r]{27/1/13\\(65.9)} & \shortstack[r]{27/1/13\\(65.9)} & \shortstack[r]{27/1/13\\(65.9)}\\
11 & 43 & \shortstack[r]{29/0/14\\(67.4)} & \shortstack[r]{6/3/34\\(14.0)} & \shortstack[r]{22/4/17\\(51.2)} & \shortstack[r]{28/1/14\\(65.1)}\\
12 & 71 & \shortstack[r]{29/0/42\\(40.8)} & \shortstack[r]{37/0/34\\(52.1)} & \shortstack[r]{36/0/35\\(50.7)} & \shortstack[r]{37/0/34\\(52.1)}\\
13 & 63 & \shortstack[r]{29/0/34\\(46.0)} & \shortstack[r]{29/0/34\\(46.0)} & \shortstack[r]{29/0/34\\(46.0)} & \shortstack[r]{29/0/34\\(46.0)}\\
14 & 43 & \shortstack[r]{26/1/16\\(60.5)} & \shortstack[r]{29/1/13\\(67.4)} & \shortstack[r]{27/2/14\\(62.8)} & \shortstack[r]{25/4/14\\(58.1)}\\
15 & 48 & \shortstack[r]{37/2/9\\(77.1)} & \shortstack[r]{34/5/9\\(70.8)} & \shortstack[r]{37/2/9\\(77.1)} & Q\\
\bottomrule
\end{tabularx}
\par\smallskip\raggedright\footnotesize Both conditions provide geometric measurements and generated views. Full also reports changes from a preceding build. The accompanying CSV gives full-precision RPR and coverage.
\end{table*}
\begin{table*}[t]
\centering\small
\caption{Final-selection and delivery coverage among the graded runs. Selected means an explicit final receipt; STEP requires that selection, BUILT status and a sealed STEP file. Independent readback P/W/U denotes PASS, WARNING and UNKNOWN. All-pass requires every applicable engineering criterion to pass.}
\label{tab:generation60-delivery}
\setlength{\tabcolsep}{4pt}
\begin{tabularx}{\textwidth}{@{}Yrrrrrr@{}}
\toprule
Condition & Graded $n$ & Selected & STEP & Readback P/W/U & First/last selected & All-pass\\
\midrule
G & 29 & 29 & 29 & 26/2/1 & 0/25 & 0\\
Full & 27 & 27 & 27 & 25/1/1 & 0/22 & 0\\
\bottomrule
\end{tabularx}
\par\smallskip\raggedright\footnotesize First/last counts compare the explicit final with the first and last executed receipts; these subsets can overlap. I and Q remain in the allocation table and outside graded engineering denominators.
\end{table*}

The 56 graded submissions span 14.0\% to 90.4\% RPR (Table~\ref{tab:generation60-tasks}). Twelve drawings have both repeats in both conditions. The prespecified sensitivity analysis excludes drawings 01 and 03 and contains 51 of its 52 planned grades. Table~\ref{tab:generation60-summary} accounts for all 60 sessions.

All 56 graded runs selected a built candidate and exported a sealed STEP file
(Table~\ref{tab:generation60-delivery}). Independent readback returned
51 \PASS{}, three warnings and two \UNKNOWN{} results. Both unresolved results
occur on drawing 11, in G repeat 2 and Full repeat 1. In nine runs, the selected candidate came from the last build.
The final logged operation in each of those runs was a review.

\paragraph{How the model received revision feedback.}
All 27 graded Full sessions received a version comparison through an ordinary build or review response. Of 115 such responses, 61 included a comparison and 60 reported at least one change. Agents named a baseline in 57 requests. 

\subsection{Separately allocated replacement sessions}
\label{sec:replacement-results}
\begin{table*}[t]
\centering\small
\caption{Three new sessions on the interrupted targets. Each used the original drawing, condition, requirement bank and three-hour budget. The final two columns record explicit selection and independent STEP readback.}
\label{tab:replacements3-results}
\setlength{\tabcolsep}{4pt}
\begin{tabularx}{\textwidth}{@{}llrlrZrrll@{}}
\toprule
Drawing & Condition & Repeat & Original & $N$ & New P/F/U & RPR & COV & Selected & Readback\\
\midrule
01 & Full & 1 & I & 47 & 24/1/22 & 51.06 & 53.19 & Yes & PASS\\
03 & G & 1 & I & 74 & 35/0/39 & 47.30 & 47.30 & Yes & PASS\\
03 & Full & 2 & I & 74 & 35/0/39 & 47.30 & 47.30 & Yes & PASS\\
\bottomrule
\end{tabularx}
\par\smallskip\raggedright\footnotesize RPR and COV are percentages. The original outcomes appear in the preceding allocation table.
\end{table*}
Each replacement selected its last build, and all three selected STEP files passed independent readback (Table~\ref{tab:replacements3-results}). Across 63 attempts, the two cohorts provide scores for 59 target slots. Drawing 15, Full repeat 2, remains ungraded.

\subsection{Companion generation archives}
The historical drawing archive contains one selected output per model,
drawing and tool setting, with workflow-specific budgets
(Table~\ref{tab:study-scope}). These records provide the archived CAD for
the drawing gallery. The text archive contains independent reviews against
41 common geometric checks for Sol and Astra in both workflows and for Opus
without project tools. The archived Opus workflow used medium reasoning
effort and a one-hour budget. The companion data give individual scores,
complete contrasts, and CAD availability by family. The drawing results are indexed in \sourceid{historical-drawing-summary.csv}, and the text contrasts in \sourceid{text-blind41-contrasts.csv} and \sourceid{opus-text-common41-history.csv}.

\subsection{Edits across successive CAD builds}
In the four-drawing shared-start study, mean RPR was 46.69\% with execution feedback, 56.94\% with geometric measurements, 58.29\% with measurements and views, and 54.61\% with version comparisons added. The counts printed in main Table~2 give a pooled gain of $+3.16$ percentage points for version comparisons (835 to 863 passes out of 886 checks across 15 drawings). In the four-drawing study, the difference was $-3.68$ percentage points. We averaged RPR over two repeats per condition within each drawing, then weighted the four drawings equally. These runs used the original model-visible feedback and were scored offline with the same v6 evaluator (Sec.~\ref{sec:revision-protocol}). The companion files \sourceid{ablation48-summary.csv} and \sourceid{ablation48-contrasts.csv} give all six conditions and their paired contrasts.

\paragraph{Changes between adjacent successful builds.}
The independent replay covers all 48 sessions. Among 221 check transitions
from \FAIL{} to \PASS{}, 174 coincide with a CAD change involving a role
used by the check. The remaining 47 transitions have unresolved edit
attribution. Of these totals, the sixteen component-based sessions account
for 74 and 27, respectively. All 35 transitions from \UNKNOWN{} to \PASS{} occurred across a
geometry change. They count newly verified passes, since the initial states
had no measured counterexample. These counts compare adjacent builds.
Section~\ref{sec:cases} traces two individual repairs to the affected parts
and measurements.

\paragraph{Trajectory accounting.}
One intermediate \PASS{}$\rightarrow$\FAIL{} transition was repaired in a later
build. Five \PASS{}$\rightarrow$\UNKNOWN{} transitions also occurred across the
48 sessions. Every session selected its last successful build. Twenty selected
STEP files carried transfer warnings.

\paragraph{Revision-interface diagnostics.}
Seventeen comparisons in the model-visible interface reported 390
part-change entries triggered by file-hash changes. A later interface version
filters these entries and changes the priority of evidence-loss diagnostics.
The 48-session study used the earlier interface.

\subsection{Loaded gear-pair revision and independent replay}
\label{sec:physics-results}
We examine independently recorded trajectories for two sets of gear revisions.
Four sessions share a controlled gear pair with an authored perturbation.
Eight sessions start from two model-generated pairs that failed geometry
admission. Each replay uses the selected gear solids and the fixed loads
for that starting pair.

\paragraph{Physical contract.}
Each gear is supported on an explicit ideal spindle. The operator applies a fixed
input torque and an opposing output load, and contact between the submitted tooth
surfaces produces the motion. It uses density $7800$\,kg/m$^3$, zero gravity,
zero friction and restitution, a swept collision radius of $10^{-6}$\,m, and a
duration of $0.08$\,s. The base time step is $2.5\times10^{-5}$\,s, with 5,000
solver iterations and tolerance $10^{-8}$. Fixed torques differ by seed and are
held across revisions of that seed; they are listed in
Table~\ref{tab:physics-contract}.

\begin{table}[t]
\centering\small
\caption{Fixed physical operators. Torques are in N\,m. The output value is the
opposing load magnitude. The expected angular ratio is $1/2$ with opposite
rotation.}
\label{tab:physics-contract}
\setlength{\tabcolsep}{3pt}
\begin{tabularx}{\linewidth}{@{}Yrr@{}}
\toprule
Starting case & Input torque & Output load\\
\midrule
Controlled pair & 0.0153762 & 0.00307524\\
Natural function-request pair & 0.0153551 & 0.00307102\\
Natural standards-request pair & 0.0171280 & 0.00342561\\
\bottomrule
\end{tabularx}
\end{table}

Geometry admission requires stable initial overlap measurements no greater than
$0.01$\,mm$^3$. The three dynamic predicates use signed angular displacements:
$\Delta\theta_{\mathrm{in}}>0.1$\,rad,
$\Delta\theta_{\mathrm{out}}<-0.02$\,rad, and
$|\Delta\theta_{\mathrm{out}}+0.5\Delta\theta_{\mathrm{in}}|<0.02$\,rad.
Numerical qualification compares the base trajectory with a 10,000-iteration
solver replay at the same time step and a 10,000-iteration replay at half the
time step. All three executions must complete, pass their solver qualification,
and agree on the three predicate judgments. The relative span of each signed
terminal displacement and total terminal kinetic energy must be at most 0.01,
normalized by the absolute base value with floors of $10^{-6}$\,rad and
$10^{-8}$\,J, respectively. Joint acceptance requires passing the physical, numerical and engineering checks. These checks measure startup under load with ideal spindle supports.

\begin{table*}[t]
\centering\small
\caption{Independent replay of selected gear-revision artifacts. V/W denote
visible/withheld physical feedback. Numerical PASS counts match Physical PASS
in each row (2, 2, 4 and 2). Joint PASS requires physical, numerical and
engineering checks to pass. One natural W session ended before selection and
remains in the planned count.}
\label{tab:physics-outcomes}
\setlength{\tabcolsep}{5pt}
\begin{tabularx}{\textwidth}{@{}Ylrrrrr@{}}
\toprule
Starting cohort & Feedback & Planned & Evaluable & Physical PASS & Engineering PASS & Joint PASS\\
\midrule
Controlled perturbed pair & V & 2 & 2 & 2 & 2 & 2\\
Controlled perturbed pair & W & 2 & 2 & 2 & 2 & 2\\
Natural model-generated pairs & V & 4 & 4 & 4 & 2 & 2\\
Natural model-generated pairs & W & 4 & 3 & 2 & 2 & 2\\
\bottomrule
\end{tabularx}
\end{table*}

\paragraph{Controlled starting pair.}
The failed seed is numerically qualified but has a terminal ratio residual of
$1.791$\,rad. After one new build, both repeats in each feedback condition passed
the physical, numerical and engineering checks. Their base replay has input
displacement $0.38723$\,rad, output displacement $-0.19166$\,rad, and residual
$0.00196$\,rad. The largest relative numerical span is approximately
$1.58\times10^{-4}$. 

\paragraph{Natural seeds.}
Both natural starting pairs failed geometry admission because of initial
interpenetration. The recorded dynamic outcomes begin with their revisions.
Of eight planned sessions, seven produced selected artifacts.
All four visible-feedback artifacts passed the physical and numerical checks,
and two also passed the engineering checks. In the withheld group, two
artifacts passed all three, one had unresolved physical and numerical checks
and failed engineering, and one session ended with an infrastructure error
before final selection. Four of seven evaluated artifacts met joint acceptance
across the eight planned sessions. In the unresolved replay, the relative
numerical span was 0.846 against a threshold of 0.01.

\paragraph{Protected-material checks.}
The three engineering-failing natural artifacts violate the material-retention
contract outside the permitted editing region. For the function-request seed,
visible repeat one adds 40.169946\,mm$^3$ to the protected pinion region and
removes 0.146076\,mm$^3$ from the protected wheel region. Visible repeat two
removes 0.150313\,mm$^3$ from the protected wheel region. Withheld repeat two
adds 40.169946\,mm$^3$ to the protected pinion region and removes
0.084551\,mm$^3$ from the protected wheel region. The material-retention results agree across both geometric tolerances.

Figures~\ref{fig:physical-cad} and~\ref{fig:physical-motion} show the controlled
repair and its measured motion. The independent evidence check verifies 162
source-file hashes (140 STEP files and 22 geometry metadata files) and all 36
retained native trajectories: three numerical
settings for eleven selected final artifacts, plus the three controlled-seed
trajectories. Recorded endpoint angles and kinetic energy agree with the
tabulated replay records and plotted endpoints.

\FloatBarrier
% --- cases ---
\section{Generated CAD and Recorded Revisions}
\label{sec:cases}

\paragraph{Safety-valve outlet reach (task in main Fig.~3).}
We independently remeasured two archived Sol submissions for drawing~11. Requirement 11-D04 measures the transverse distance from the main valve axis to the outer end of the side connector. With the axis at $x=0$, the endpoints are $x=-104$\,mm without project tools and $x=-121$\,mm with them. The first outlet falls 17\,mm short of the drawing target and the second meets it. The source record identifies the two STEP files used for these measurements. Both carry transfer warnings.

\subsection{From-scratch final geometry}
Astra generated each axial piston pump in Fig.~\ref{fig:generation60-finals} from the drawing and an empty CAD state. All four selected models pass STEP readback. On the same 65 requirements, the model from Full repeat~1 passes 26, fails one and leaves 38 unresolved. Table~\ref{tab:generation60-tasks} gives the corresponding counts for every planned submission.

\subsection{Bore diameter and assembly-wide clearance}
\begin{figure*}[p]
\centering
{\setlength{\tabcolsep}{1pt}\begin{tabular*}{\textwidth}{@{\extracolsep{\fill}}cccc@{}}
\multicolumn{2}{c}{\small\bfseries Geometry + views} &
\multicolumn{2}{c}{\small\bfseries Full}\\
\cmidrule(lr){1-2}\cmidrule(lr){3-4}
\footnotesize Repeat 1 & \footnotesize Repeat 2 & \footnotesize Repeat 1 & \footnotesize Repeat 2\\[2pt]
\includegraphics[width=.23\textwidth]{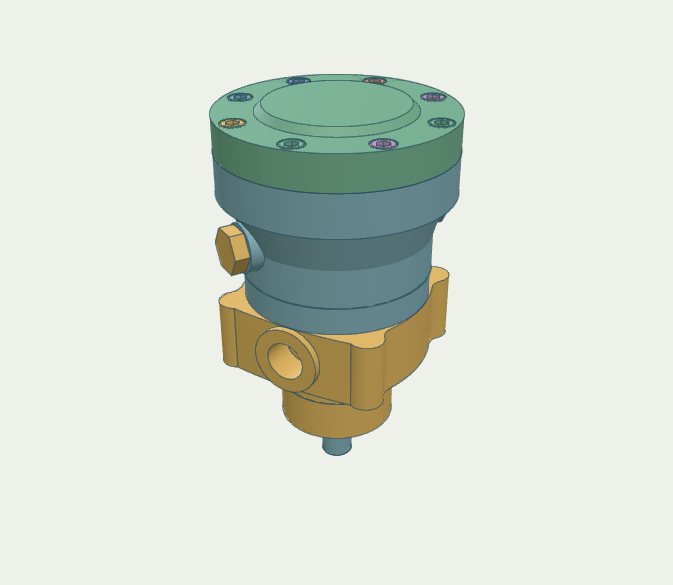} &
\includegraphics[width=.23\textwidth]{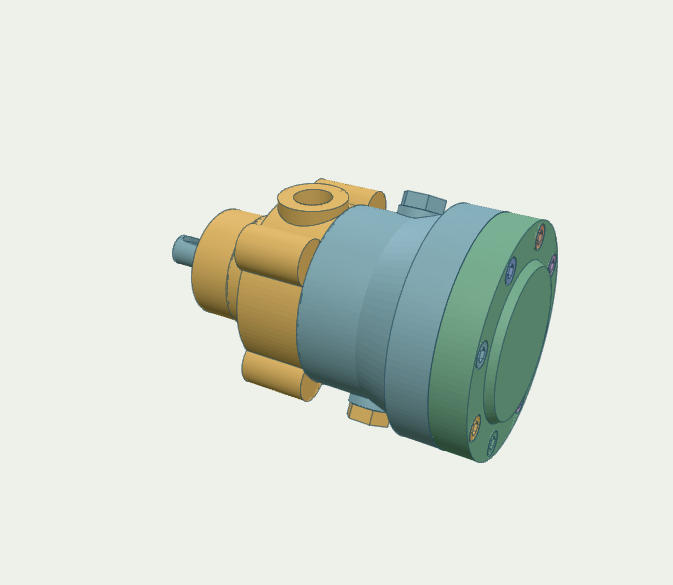} &
\includegraphics[width=.23\textwidth]{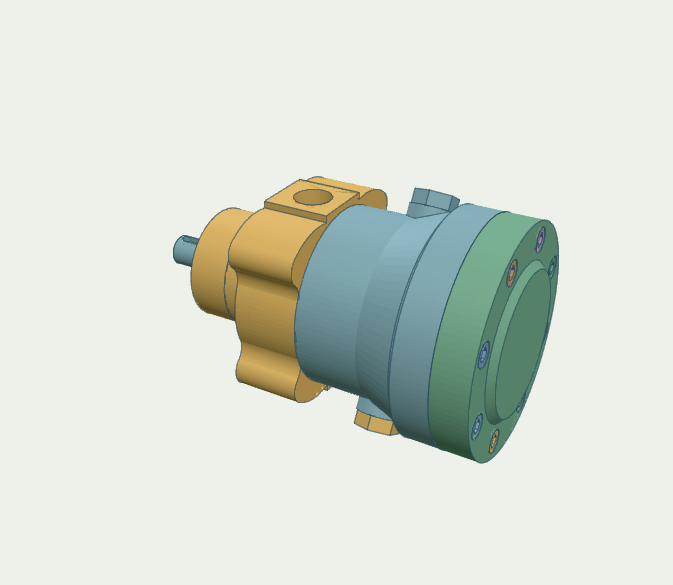} &
\includegraphics[width=.23\textwidth]{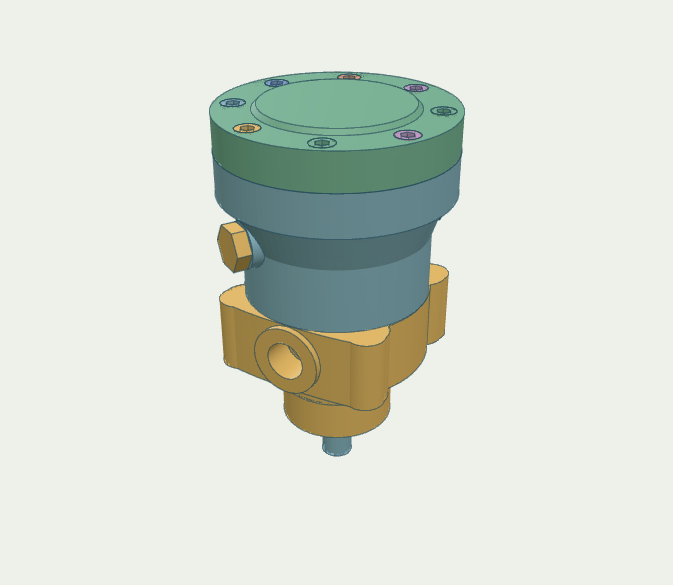}\\[-1pt]
\footnotesize 28 / 0 / 37 & \footnotesize 27 / 0 / 38 &
\footnotesize 26 / 1 / 38 & \footnotesize 27 / 0 / 38
\end{tabular*}}
\caption{Four selected CAD models for drawing 02, the axial piston pump. Each view shows all 56 solids at their submitted placements. All panels use the same camera direction $(0.8,-1.4,0.9)$, Z-up and a $36^\circ$ field of view, with scale fitted separately to each model. The counts give PASS / FAIL / UNKNOWN for the same 65 requirements.}

\label{fig:generation60-finals}
\par\vspace{12pt}

\begin{minipage}{0.72\textwidth}
\centering
\includegraphics[width=.94\linewidth]{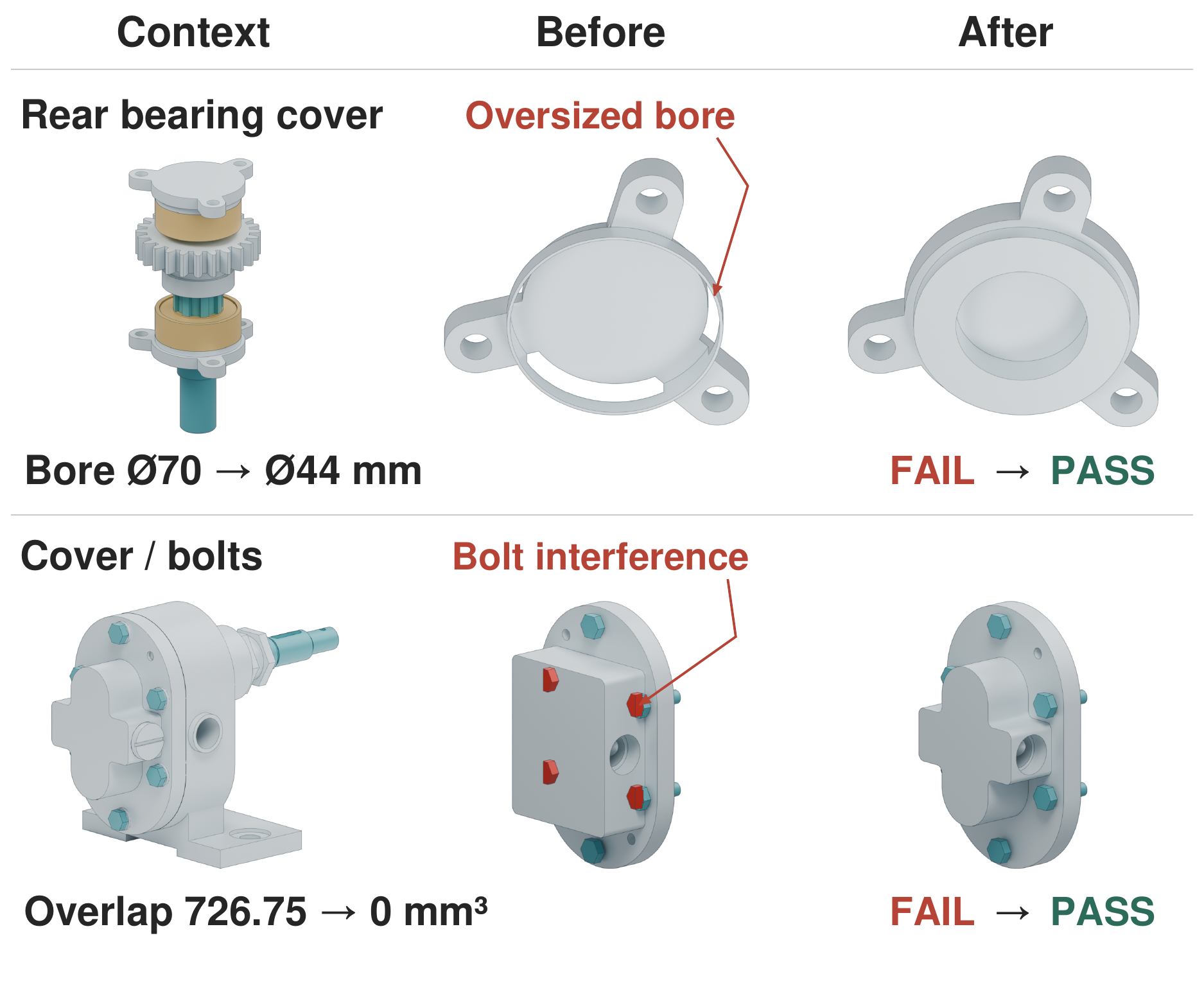}
\caption{Recorded Astra revisions from main Fig.~4. At top, the ZPT35 cover
bore narrows from 70 to 44\,mm. Below, the ZPT25 cover gains bolt recesses
and then a rounded boss. Each sequence uses a fixed camera and scale. Red shows
the measured B-Rep intersections projected through the cover.}
\label{fig:recorded-revision}
\par\vspace{7pt}
\captionof{table}{Interface and assembly-wide checks for the revisions in
Fig.~\ref{fig:recorded-revision}.}
\label{tab:trajectory-checks}
{\small
\setlength{\tabcolsep}{4pt}
\begin{tabularx}{\linewidth}{@{}Ylll@{}}
\toprule
Requirement & Start & Revision 1 & Revision 2\\
\midrule
ZPT35 bore 01-D18 & FAIL & PASS & --\\
ZPT35 global intersection & FAIL & UNKNOWN & --\\
ZPT25 four cover overlaps & FAIL & PASS & PASS\\
ZPT25 connection 07-S02 & FAIL & FAIL & PASS\\
\bottomrule
\end{tabularx}}
\end{minipage}

\end{figure*}

The ZPT35 repair in main Fig.~4 comes from Astra's second geometry-and-views
repeat on the shared starting design. Between the first two saved checks,
the rear cover bore narrows from 70 to 44\,mm and passes 01-D18. The cover
and bearing retain their placements, and the bearing geometry stays fixed
(Fig.~\ref{fig:recorded-revision}).

Across the assembly, the revision changes eleven of 36 part geometries and 51
of 67 instance placements. The assembly-wide intersection check moves from
\FAIL{} to \UNKNOWN{}, leaving overall clearance unresolved
(Table~\ref{tab:trajectory-checks}).

\subsection{Clearance and seating across two revisions}
In the first advisory-retention repeat for ZPT25, the cover initially
intersects four bolts by 181.68738\,mm$^3$ each (726.74952\,mm$^3$ in total).
The first revision cuts bolt recesses, clearing all four overlaps. The
fastener-connection check 07-S02 still fails. The second revision rounds the
boss, and 07-S02 passes with the recesses intact.

The final static check passes across 351 instance pairs. Between the displayed
endpoints, five part geometries change and eleven stay fixed. Only the two
locating pins change placement. The cover and bolts retain their placements.

\subsection{Reading a revision trace}
Each trace links the feedback delivered on a build to the next edit, execution
and measurement. In ZPT25 the measurements distinguish the revision that
cleared the bolts from the one that seated the fasteners. Every session in the
frozen 48-session study selected its last successful build.

\subsection{Physical repair on the submitted geometry}
The controlled gear pair starts with a truncated input pinion in the
mixed-provenance seed (Fig.~\ref{fig:physical-cad}). All four revisions
restore a toothed pinion that transmits motion under the same installation
and loads, with physical feedback visible in two runs and withheld in two.

Figure~\ref{fig:physical-motion} shows the angular displacements sampled during
independent base replay. In the seed, the input rotates about 3.53\,rad
without establishing opposite output motion. In all four revisions, the gears
rotate in opposite directions and meet the ratio-residual threshold.

\subsection{Figure provenance}
The source index records the geometry, camera settings and checksums for the
revision views and the simulator signals for the motion plots. The gear-pair
projections share a world-coordinate frame across all five geometries.

\clearpage
\clearpage
\twocolumn[{
\begin{minipage}{\textwidth}

\centering
\includegraphics[width=\textwidth]{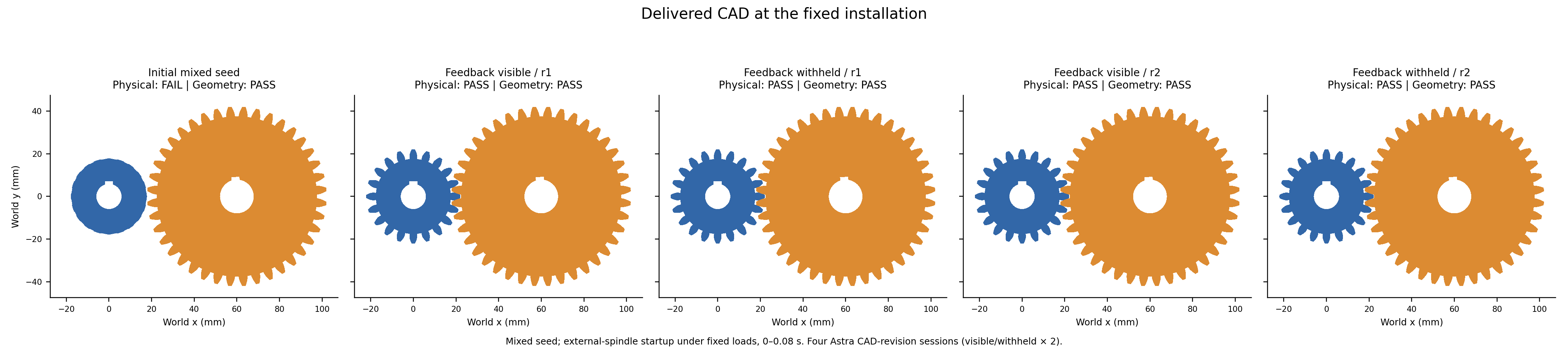}
\captionof{figure}{Controlled gear-pair revision under fixed installation and loads.
Orthographic XY projections are tessellated from the actual read-back STEP
surfaces, with common world limits and physical scale. Blue denotes the input
pinion and orange the output gear. The initial mixed-provenance seed fails the
physical check; all four model revisions pass the physical and protected-geometry
checks. The operator uses ideal external spindles and a 0--0.08\,s startup.}
\label{fig:physical-cad}
\par\vspace{10pt}

\centering
\includegraphics[width=0.88\textwidth]{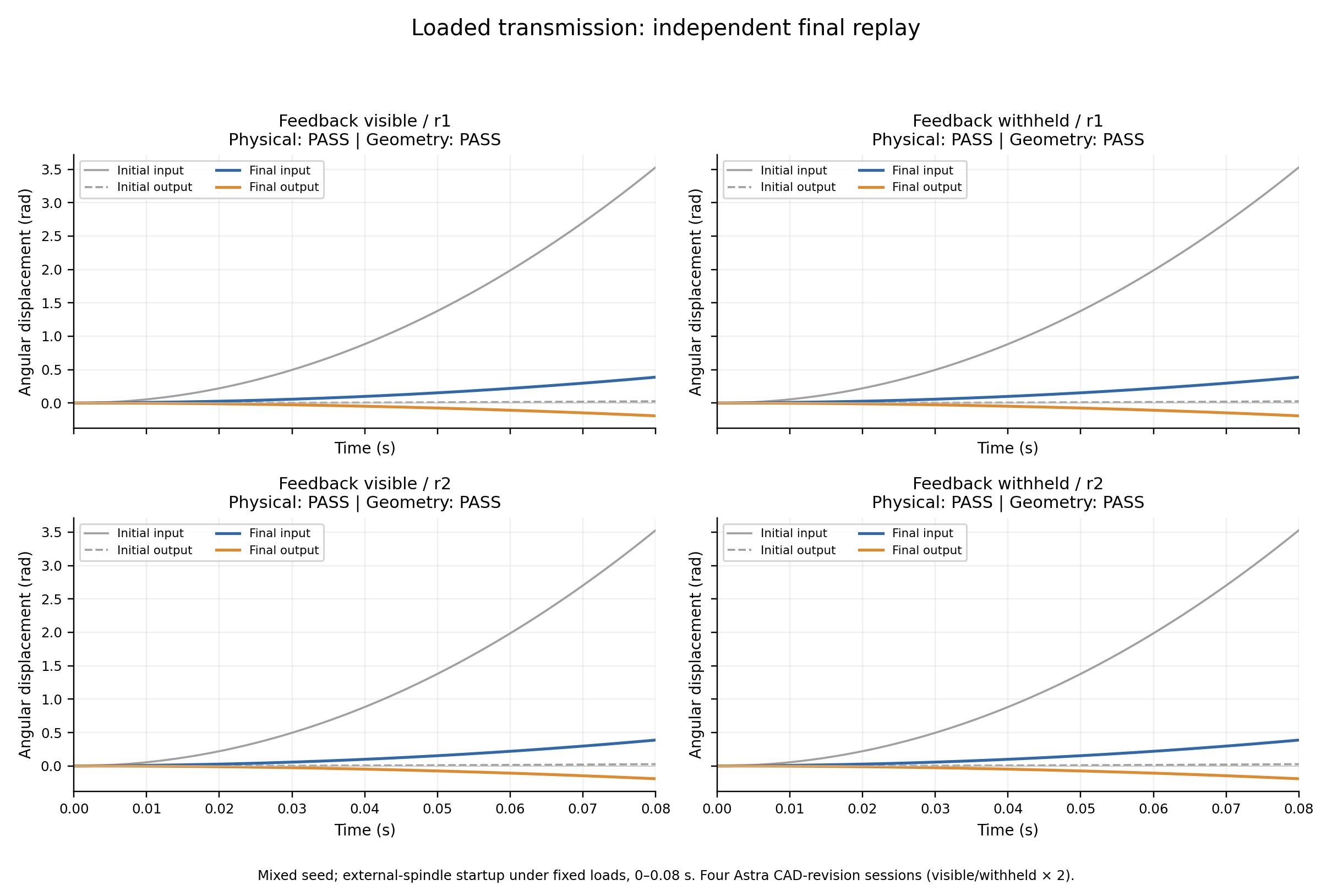}
\captionof{figure}{Independent loaded replay of the four selected final artifacts. Gray
curves are the common failed starting geometry, while blue and orange curves are
the selected final's input and output angular displacements. The same fixed
loads and base settings are used throughout. Both repeats passed in each feedback condition under these loads. Section~\ref{sec:physics-results} gives the results at finer solver settings.}

\label{fig:physical-motion}

\end{minipage}
\vspace{8pt}}]

% --- resources ---
\section{Resources and Reproduction}
\label{sec:cost}

\subsection{Accounting units}
A session's token total sums usage across its calls. Input includes cached tokens, and output includes reasoning tokens when the provider includes them in its output count. Active time includes provider waits and tool execution. Elapsed time also includes setup.

\subsection{Drawing size and the cost of generation}
\label{sec:part-cost}
\begin{figure*}[t]
\centering
\includegraphics[width=\textwidth]{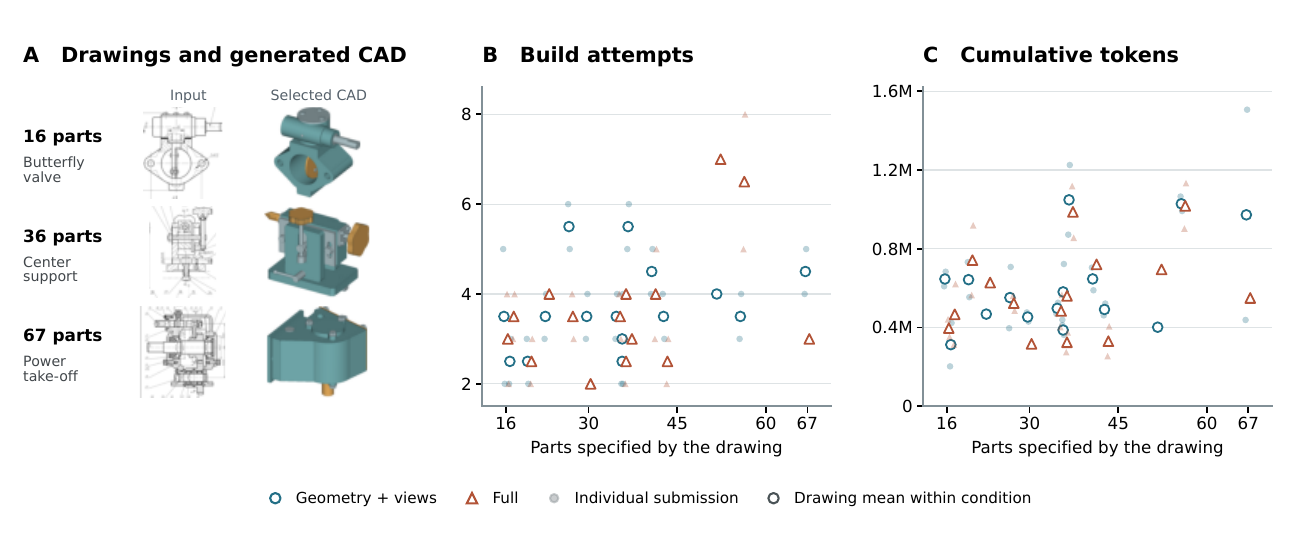}
\caption{\textbf{Cost of generating CAD from drawings.} The three drawings at left have the smallest, median and largest parts lists by instance count. Each is paired with an Astra output for the same input from the historical drawing comparison. The two plots show 56 graded submissions from a separate Astra generation study. Light marks show submissions and open marks show means within each drawing and feedback condition. Repeated instances each count once. Horizontal offsets separate overlapping marks.}

\label{fig:part-cost}
\end{figure*}

The 15 input drawings specify 16--67 instances across 13--36 distinct parts-list entries. Each appears in both conditions. The 29 Geometry+Views and 27 Full submissions used 2--8 build attempts and 202{,}707--1{,}506{,}498 tokens each. A build attempt counts each whole-program execution, including the first build and failed executions. A review of an existing build adds no execution.

Within each feedback condition, we averaged the available repeats for each drawing. We compared constant, linear and quadratic models using absolute prediction error, holding out one drawing at a time. For both build attempts and token use in each condition, the constant model fell within one standard error of the lowest error. Selecting the simplest model within that margin favored the constant model, including when size was measured by parts-list entries or by the evaluation inventory.

For drawing~02, Full repeat~1, the second build reported 11 changed parts and three changed instances. Section~\ref{sec:new-results} describes the version comparisons delivered during these runs.

\subsection{Resources for main Table~2}
\label{sec:shared-start-resources}
Main Table~2 specifies 15 drawings and three repeats per condition (45 sessions). The archive does not link these sessions to token totals, build counts or wall times, so per-condition medians are unavailable.

\subsection{Additional generation resources}
\begin{table*}[t]
\centering\small
\caption{Resources for the original generation study. Graded/Q counts graded submissions and protocol faults. Metered counts complete usage records among attempts with a terminal record. Each median gives its sample size.}
\label{tab:generation60-resources}
\setlength{\tabcolsep}{4pt}
\begin{tabularx}{\textwidth}{@{}Yrrrrrrr@{}}
\toprule
Condition & Graded/Q & Missing rows & Metered & Tokens (k; $n$) & Builds ($n$) & Active (min; $n$) & Elapsed (min; $n$)\\
\midrule
G & 29/0 & 1 & 29/29 & 521.91 (29) & 4.00 (29) & 12.75 (29) & 12.77 (29)\\
Full & 27/1 & 2 & 27/28 & 563.71 (28) & 3.00 (28) & 12.84 (28) & 12.86 (28)\\
\bottomrule
\end{tabularx}
\par\smallskip\raggedright\footnotesize The Full token median includes the recorded lower bound for one protocol fault. The three interrupted attempts lack terminal usage records. Active time includes tool calls and provider waits. Elapsed time also includes setup.
\end{table*}

\begin{table*}[t]
\centering\small
\caption{Resources for the three new sessions on interrupted targets. Tokens are in thousands. Builds count whole-program executions. All three sessions have complete provider usage.}
\label{tab:replacements3-resources}
\setlength{\tabcolsep}{4pt}
\begin{tabularx}{\textwidth}{@{}YYrrrrrr@{}}
\toprule
Drawing & Condition & Repeat & Metered & Tokens (k) & Builds & Active (min) & Elapsed (min)\\
\midrule
01 & Full & 1 & Yes & 1951.28 & 5.00 & 67.51 & 67.51\\
03 & G & 1 & Yes & 430.23 & 4.00 & 13.29 & 13.30\\
03 & Full & 2 & Yes & 363.40 & 3.00 & 11.69 & 11.70\\
\bottomrule
\end{tabularx}
\par\smallskip\raggedright\footnotesize The three sessions used 2,744,921 tokens and twelve builds in total.
\end{table*}

Table~\ref{tab:replacements3-resources} gives the additional cost of the three replacement sessions. A total across all 63 attempts would also require complete usage for the interrupted sessions and the protocol fault.

\subsection{Physical computation and numerical evidence}
The gear-pair study allowed four physical checks per session with a 900-second timeout per request. Independent replays use the selected STEP under the same installation and loads. The base replay records 3,201 samples over 0.08\,s. Halving the time step gives 6,401 samples of the same design. Each replay records numerical qualification and the engineering check outcomes.

\subsection{Recomputing the tables}
The scripts recompute the supplementary study tables from task and session records. Each source entry identifies the study, condition and evaluator. Section~\ref{sec:main-table-reconstruction} gives the arithmetic for the main tables. Repeating a geometric measurement requires the selected STEP, its feature or role bindings, and the corresponding evaluator.

Checksums were independently verified for the selected STEP files and grades. For eight early generation sessions, the available logs differ from their stored checksums. The index records both values.

\section{Supporting Assembly Studies}
\label{sec:support}

These studies exercise constraint and motion checks on supplied geometry.
They establish supporting harness behavior separately from CAD generation,
and their acceptance rates are not pooled with the generation results.

\subsection{Mate synthesis under fixed part geometry}

This study evaluates mechanical constraint synthesis with supplied part geometry.
The model receives immutable parts, B-Rep-derived candidate ports, the target pose
of every instance, and an orthonormal basis for the required local motion
subspace. It predicts mate types, instance pairs, candidate endpoints, mate
parameters, and the declared number of degrees of freedom. Source mate identities
are withheld; any connected mate set that realizes the specified motion is
accepted, and part geometry and target poses are fixed.

\paragraph{Cases and acceptance.}
The frozen test set contains 35 assemblies from the admitted AutoMate
pool~\cite{jones2021automate}: 20 simple, 10 medium, and 5 hard cases. Selection
uses a fixed hash order after excluding 99 previously used cases and their
source-part identities. Reference submissions pass on all 35 cases; single-mate
and shuffled-candidate negative controls fail on all 35 cases each.

A submission passes when every instance is connected to a fixed instance, all
mates hold at the target configuration with maximum scaled residual at most
$10^{-8}$, the constraint domains are valid, and the declared degrees of freedom
match the specification. The computed and required motion subspaces must have
equal dimension and maximum principal angle at most $10^{-4}$\,rad, so acceptance
checks the permitted motion directions as well as their number, at the supplied
configuration.

\paragraph{Feedback conditions.}
All conditions use GPT-5.6 Sol with medium reasoning effort and three repetitions
per case, giving 105 groups per condition. One-shot generation submits a single
candidate. Status and diagnostic feedback each permit up to 16 checker calls
followed by a final submission, with the first submitted result used for
evaluation. Status feedback reports the overall outcome and format or connectivity
issues; diagnostic feedback additionally returns per-mate residuals, declared and
measured degrees of freedom, motion-subspace dimensions and angles, and failure
reasons. The status--diagnostic comparison changes feedback content under the same
call budget; comparison with one-shot generation additionally changes the
opportunity to revise.

Independent best-of-17 sampling generates up to 17 candidates in separate
contexts. The host evaluates each candidate and stops at the first PASS; checker
feedback is not returned to the generating model. Conditions are rotated within
cases and repetitions.

\begin{table*}[t]
\centering\small
\caption{\textbf{Mate-synthesis acceptance and resources.} Each condition covers 105 groups from 35 cases, including any ungraded group.
The resource columns give means per group. Tokens are in thousands and
noncached tokens comprise uncached input and output. Time sums candidate
session durations within each group.}
\label{tab:supp-mate}
\setlength{\tabcolsep}{3pt}
\begin{tabularx}{\linewidth}{@{}Xrrrrr@{}}
\toprule
Condition & PASS & Rate (\%) & Total (k) & Noncached (k) & Time (s)\\
\midrule
One-shot & 75 & 71.43 & 58.1 & 51.1 & 194.4\\
Status feedback & 101 & 96.19 & 304.7 & 68.7 & 252.7\\
Diagnostic feedback & 100 & 95.24 & 335.0 & 77.7 & 238.9\\
Best-of-17 & 104$^{\ast}$ & 99.05 & 130.6 & 117.9 & 372.7\\
\bottomrule
\end{tabularx}
\end{table*}

$^{\ast}$One best-of-17 group has five failed candidates followed by a sixth whose
grading raises an exception; it is recorded as ungraded and receives no further
candidates, and all resource accounting includes the completed sixth session.

Paired intervals resample the 35 cases 200,000 times, retaining all three
repetitions within each case, with seed 20261022. They are pointwise percentile
intervals without multiple-comparison adjustment. Status feedback raises
acceptance by 24.76 points over one-shot generation, with a
95\% percentile bootstrap interval of $[14.29, 36.19]$. The diagnostic gain is
23.81 points $[11.43, 36.19]$; diagnostic minus status is $-0.95$ points
$[-6.67, 4.76]$. The independent-sampling stream reaches 80, 92, 97, 101, 104, and
104 accepted groups at $K=1,2,4,8,16,17$; its $K=1$ candidates are separate from
the one-shot condition.

The four conditions use 105, 105, 105, and 183 candidate sessions for 498 sessions
and 497 completed grades; status and diagnostic feedback make 255 and 294 checker
calls. Status feedback combines 96.19\% acceptance with fewer noncached tokens and
less cumulative session time than independent best-of-17 sampling, and its larger
total-token count includes the cached input accumulated during interactive
revision.

\subsection{Controlled pose repair and sampled motion}

The pose-repair study tests whether local edits restore mechanical relations while
preserving the existing design. It contains six fault-injected tasks: two
mate-pose violations, two initial interferences, and two interferences along a
prescribed mechanism path. Four source assemblies are admitted AutoMate models,
each with six instances; the two mechanism cases are a project-authored four-bar
linkage and crank-slider. All faults are introduced before the model runs, and the
task does not identify the faulty instance or supply its correct pose.

\paragraph{Editing contract and feedback.}
The model may edit permitted instance poses while preserving geometry, instance
identities, fixed flags, ports, mates, couplings, and drive states. The mechanism
cases also permit an installation block to translate within specified X/Y bounds,
with height and orientation fixed. Saved CAD is accepted on its engineering checks
rather than on equality to a reference repair.

GPT-6 Sol with medium reasoning effort runs each of the six cases once under each
of three feedback conditions. The basic condition receives execution records;
status feedback adds the overall engineering judgment; diagnostic feedback adds
detailed engineering observations. All conditions share geometric measurement,
rendering, build validation, editing permissions, and the final evaluator. They
permit up to 24 model responses, 480{,}000 cumulative input-plus-output tokens as a
soft cap, 1{,}800 seconds, six static checks, and two motion checks of 49 frames
each. Positive and negative controls, preservation checks, and feedback isolation
are verified before the model runs.

\begin{table}[ht]
\centering\small
\caption{\textbf{Controlled pose repair.} Accepted saved CAD artifacts by task
family; two cases per row and one run per case and condition.}
\label{tab:supp-pose}
\setlength{\tabcolsep}{4pt}
\begin{tabular}{@{}lrrr@{}}
\toprule
Task family & Basic & Status & Diagnostic\\
\midrule
Mate-pose violations & 2/2 & 2/2 & 2/2\\
Initial interference & 1/2 & 2/2 & 2/2\\
Path interference & 2/2 & 2/2 & 2/2\\
\midrule
All cases & 5/6 & 6/6 & 6/6\\
\bottomrule
\end{tabular}
\end{table}

\paragraph{Constraint preservation and motion checks.}
Status and diagnostic feedback each complete all six repair tasks; the basic
condition completes five. All 18 saved artifacts preserve the required fields. The
six outputs for the two mechanism tasks pass initial static checks, all-pair
collision checks at 49 sampled frames, and the prescribed moving-part pose
comparisons. Each four-bar output undergoes 490 pairwise collision checks and each
crank-slider 735; each also undergoes 147 moving-part pose comparisons, with
tolerances of 0.001\,mm in translation and $10^{-5}$\,rad in rotation. These checks
link local repair to preserved mating constraints and motion feasibility along the
sampled path.

\paragraph{Execution accounting.}
Sixteen sessions end normally; two basic-feedback sessions stop at the
per-response tool-call limit. Their saved artifacts are evaluated as delivered,
with one passing and one retaining mate violations and interference. Recorded
complete responses total at least 1{,}210{,}245 tokens for basic feedback, 968{,}698
for status feedback, and 981{,}879 for diagnostic feedback. Usage for the unreturned
portions of the two interrupted sessions remains unknown, so the basic-condition
total is a lower bound. The six-case study reports saved-CAD acceptance separately
from session termination.

\balance
{\small
\bibliographystyle{ieeenat_fullname}
\bibliography{mechcraft-supplement/source/references}
}
% --- gallery-page ---
% Final landscape gallery. Flush the portrait pages before changing the sheet.
\clearpage
\begingroup
\setlength{\paperwidth}{11in}
\setlength{\paperheight}{8.5in}
\ifdefined\pdfpagewidth
  \pdfpagewidth=\paperwidth
  \pdfpageheight=\paperheight
\else
  \AddToHookNext{shipout/background}{\special{papersize=11in,8.5in}}
\fi
\setlength{\textwidth}{9in}
\setlength{\textheight}{6.1in}
\onecolumn
\begin{figure}[p]
\centering
\includegraphics[width=.98\linewidth]{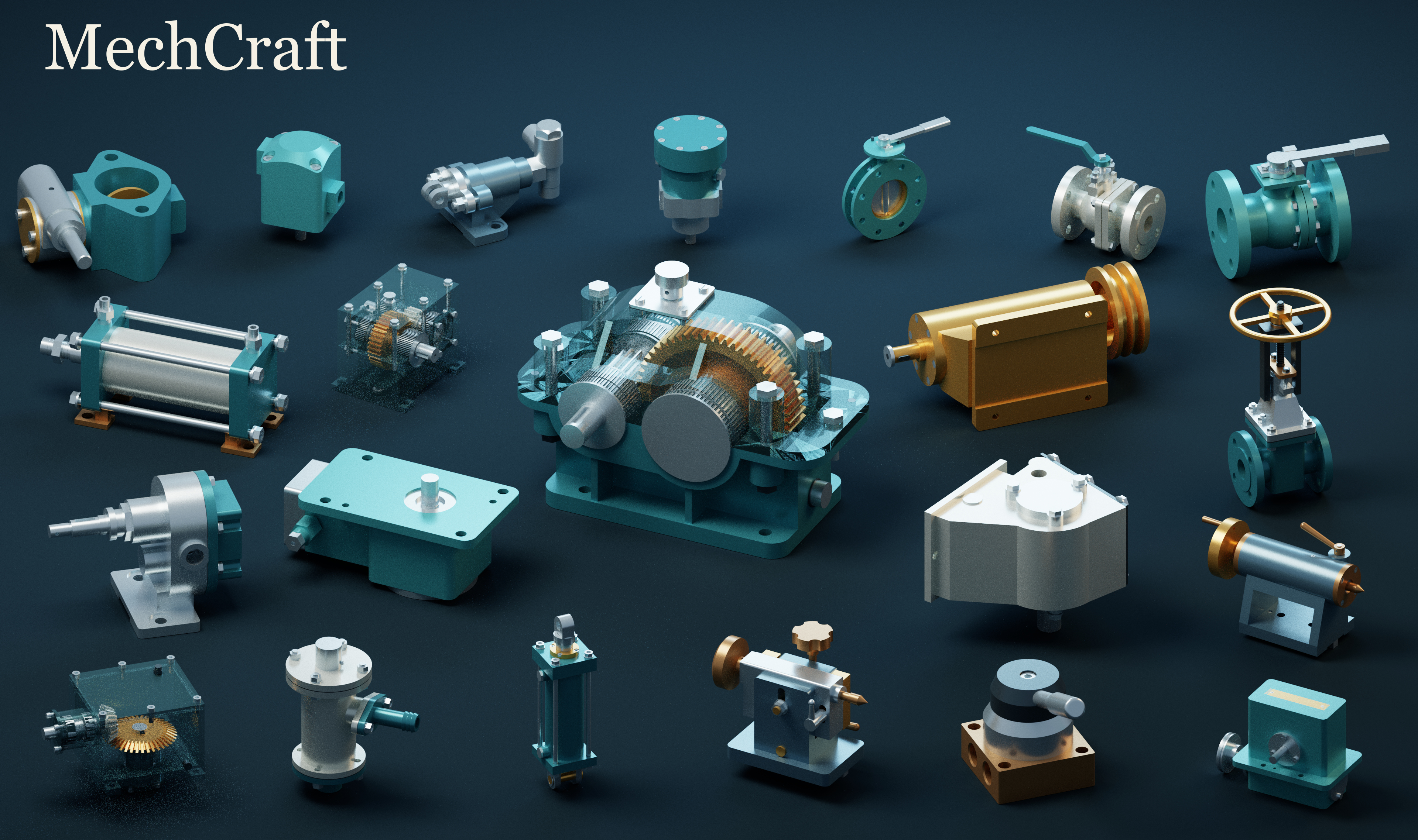}
\caption{\textbf{Generated CAD assemblies.} For each of 15 drawings, we selected the model with the most verified requirement passes among the 110 retrievable final STEP files in the historical four-model comparison. For each of seven text-specified families, we ranked submitted models by passes on shared geometric checks, using the 14 scoped CAD checks to break score ties. Each model retains its submitted part placements and is scaled independently for display. Translucent covers reveal internal gears and shafts.}

\label{fig:supp-generated-assemblies}
\end{figure}
\clearpage
\endgroup